\documentclass[preprint,11pt,authoryear]{elsarticle}

\usepackage[letterpaper,margin=1in]{geometry}
\usepackage{amsmath,amssymb}
\usepackage{graphicx}
\usepackage[section]{placeins}
\usepackage{xcolor}
\usepackage[colorlinks,allcolors=blue!50!black]{hyperref}
\hypersetup{pdftitle={Three Ways to Afford 3D Implicit FWI: Source-Receiver Reciprocity,
Frequency-Selection Encoding, and Domain Decomposition on a Field Ocean-Bottom-Node Dataset},
pdfauthor={Shaowen Wang, Tariq Alkhalifah}}

\makeatletter
\def\ps@pprintTitle{\let\@oddhead\@empty\let\@evenhead\@empty
  \def\@oddfoot{\hfil\thepage\hfil}\let\@evenfoot\@oddfoot}
\makeatother

\begin{document}

\begin{frontmatter}

\title{Three Ways to Afford 3D Implicit FWI: Source--Receiver Reciprocity, Frequency-Selection
Encoding, and Domain Decomposition on a Field Ocean-Bottom-Node Dataset}

\author[kaust]{Shaowen Wang\corref{cor1}}
\ead{shaowen.wang@kaust.edu.sa}
\author[kaust]{Tariq Alkhalifah}
\cortext[cor1]{Corresponding author.}
\address[kaust]{Physical Science and Engineering Division, King Abdullah University of Science and
Technology, Thuwal 23955-6900, Saudi Arabia}

\begin{abstract}
The total cost of one iteration of full waveform inversion in three dimensions is controlled primarily by three quantities, the number of sources that must be simulated, the number of time steps in each
simulation, and the number of grid cells updated at every iteration. In commercial 3D FWI all three
quantities can be large, and
replacing the velocity grid by a coordinate network usually only changes what is optimized but not what an iteration
costs. Applying implicit full waveform inversion (IFWI) to a three-dimensional field
ocean-bottom-node dataset therefore requires reducing the impact of the three cost quantities. To do so, we combine IFWI
 with three
established techniques. We combine a frequency-selection source encoding, which fires all sources in a single
simulation each on a frequency of its own so that a Fourier transform of the analysis window
separates them exactly, rather than on average, with a source-by-source correlation misfit, which removes
the source signature from the problem. Source--receiver reciprocity makes the few hundred nodes the
sources, which keeps the encoded record short. Finally, by dividing the grid across several graphics
processing units (GPUs), we allow the finest bands to fit in the device memory. On both the SEG/EAGE
Overthrust model and the Gorgon field data, the approach delivers high-resolution velocity models of
large three-dimensional volumes within several hours on only four GPUs.
\end{abstract}

\end{frontmatter}

\section{Introduction}
\label{sec:intro}
Full waveform inversion (FWI) \citep{Tarantola1984}, in spite of its potential, faces two critical
challenges. Its misfit is not convex with respect to the model, so starting with predicted arrivals that start
more than half a period away from the observed ones can lead the inversion to a local minimum; a good
starting model and a frequency continuation strategy can widen the basin of attraction but do not
fully mitigate the problem \citep{Bunks1995, Virieux2009}, especially if the problem is also exacerbated by poor illumination, resulting in it being underdetermined.
As a result, we also need some form of regularization: a penalty term is added to an objective function to incorporate prior knowledge or impose constraints, thereby stabilizing the inverse problem and promoting physically plausible solutions. If this term is strongly added to the objective function, resulting in a strong penalty, it often reduces the resolution and smooths out the structure, and too weak a penalty lets noise and acquisition footprint creep into the
model \cite[]{Tikhonov1963,Tarantola2005}.

Replacing the gridded model by a coordinate network helps with both challenges. In implicit full
waveform inversion (IFWI), the model becomes $v(\mathbf{x}) = f_{\theta}(\mathbf{x})$, where
$f_{\theta}(\mathbf{x})$ represents a neural network with input coordinate values, $\mathbf{x}$, and
the inversion solves for the network weights, $\theta$ \citep{Sun2023}. A neural network representation
of the model has also been used for the joint inversion of seismic, gravity and direct current
resistivity data \citep{Zhang2026Joint}. Such a coordinate network excels in
representing smooth, coherent functions, and thus, regularizes without an explicit penalty, and
optimizing its weights allows for a search space that accommodates starting from random
initialization rather than a carefully built background model. However, the price for that is
convergence speed: since the weights have semi-global influence on the model area, we must update many
of them to exert the proper change to a specific area, so the high wavenumber components of the model update appear only after
thousands of iterations. A multi-resolution feature grid removes that bottleneck by making the
features local, in which each coordinate value is represented by a few entries from a grid hierarchy \citep{Mueller2022}.
As a result, \citet{WangHash2025} split the inversion into two components: a network with purely sinusoidal activations
recovers the background velocity first, and a multi-resolution feature grid adds the
high-resolution structure, each stage using the parameterization suited to the wavenumbers it is
asked to produce.

So far, implicit inversion with feature-grid encoding has been demonstrated in two dimensions, both for
velocity inversion and FWI imaging \citep{WangHash2025, Wang2026}. Three-dimensional IFWI has been
studied with a multiscale structural similarity misfit \citep{He2026SSIM} and with a tensor-train
decomposition of the velocity model that reduces the memory of the network \citep{He2026TT}. When feature-grid IFWI is extended to three
dimensions, on a synthetic benchmark and on field ocean-bottom-node (OBN) data, the main obstacle to practicality is
not the neural network representation, but the cost of the wave-equation solves required by the inversion. To the first order, the
cost of one iteration can be written as
\begin{equation}
\label{eq:cost}
C \;\;\propto\;\; \underbrace{N_{\mathrm{src}}}_{\text{how many solves}}
                \times \underbrace{N_{t}}_{\text{steps per solve}}
                \times \underbrace{N_{\mathrm{cells}}}_{\text{work per step}}.
\end{equation}
The proposed neural network parameterization does not change this formula. In 3D, all three quantities in equation~(\ref{eq:cost}) can be large, so an inversion that is affordable in 2D becomes impractical unless these quantities are effectively
reduced.

To reduce the cost, we combine IFWI with frequency-selection source encoding, an established
technique \citep{Dai2013, HuangSchuster2018, Tromp2019}. In this approach, each source radiates its
own frequency in a single steady-state simulation. Because each frequency completes an integer
number of cycles within the analysis window, a Fourier transform separates the sources exactly,
without any crosstalk that needs to be averaged out, and all sources of an iteration cost only one
forward and one adjoint solve. The encoding also suits an implicit model representation for three reasons.
First, the misfit can be evaluated source by source by a correlation function that is insensitive to the
wavelet, so the source wavelet of the field data does not have to be estimated. Second, each
iteration compares one complex coefficient per source--receiver pair rather than a full trace, and
these coefficients are drawn from a table extracted once from the field records. Third, since the
sources are separated rather than summed, the acquisition does not need to be of fixed spread.
However, this encoding has so far been used only with gridded models. In this study, we combine it
with a coordinate-based neural network, which makes three-dimensional IFWI affordable.

In addition, two standard techniques make this combination practical at survey scale.
Source--receiver reciprocity allows us to exchange the many shots for the few hundred nodes of an OBN array, so
that the number of encoded sources, and thus the record length required by the encoding, is
manageable. Domain decomposition divides the grid among several graphics processing units (GPUs);
without it, the finest frequency bands would not fit in the device memory.
With this combination, we apply 3D IFWI to the SEG/EAGE Overthrust model \citep{Aminzadeh1995} and
to the Gorgon OBN field data, and we run each inversion on four GPUs within a few hours.

The rest of this paper is organized as follows. In Section~\ref{sec:theory}, we introduce the
reparameterized inverse problem, the frequency-selection encoding and the two supporting techniques.
In Section~\ref{sec:results}, we apply them to the Overthrust model and to the Gorgon field data.
Finally, in Section~\ref{sec:discussion}, we discuss how the three strategies interact with each
other.
\section{Theory}
\label{sec:theory}
\label{sec:ifwi}%
Conventional FWI seeks a model $\mathbf{m}$ that minimizes the misfit between the observed and
simulated data, often using the $l_2$ norm to measure such a misfit,
\begin{equation}
\label{eq:fwi}
J(\mathbf{m}) \;=\; \frac{1}{2}\sum_{s=1}^{N_{\mathrm{src}}}
   \bigl\| \mathcal{R}\,u_{s}(\mathbf{m}) - d_{s} \bigr\|^{2},
\qquad
\mathcal{L}(\mathbf{m})\,u_{s} = f_{s},
\end{equation}
where $\mathcal{L}(\mathbf{m})$ is the wave-equation operator for model $\mathbf{m}$ (here the
acoustic wave equation), $f_{s}$ is the source term, $u_{s}$ is the wavefield of source $s$ obtained
by solving the wave equation, $\mathcal{R}$ samples the wavefield at the receiver locations, and
$d_{s}$ is the observed data. Thus, $\mathcal{R}\,u_{s}(\mathbf{m})$ is the forward-modeled data corresponding to
the source $s$. The gradient $\partial J/\partial\mathbf{m}$ is computed by the adjoint-state method
\citep{Plessix2006}, which requires one forward and one adjoint solve per source.

In equation~(\ref{eq:fwi}), the model is usually represented by a grid of independent values, one
per cell. In IFWI, it is replaced by an implicit neural representation (INR),
\begin{equation}
\label{eq:inr}
v_{p}(\mathbf{x}) \;=\; \mu + \sigma\, f_{\theta}(\mathbf{x}),
\end{equation}
where $\mathbf{x}$ is the normalized coordinate, $\mu$ and $\sigma$ set the scale of the model, and
$f_{\theta}$ is a coordinate-based neural network with weights $\theta$. \citet{Sun2023} used a
sinusoidal representation network (SIREN), which is a multilayer perceptron (MLP) with sine
activations, as $f_{\theta}$. \citet{WangHash2025} placed a multiresolution feature grid
\citep{Mueller2022} before a relatively small MLP. The feature grid makes the features local and thus
accelerates the convergence of the high wavenumbers. Both examples in this paper use this form. The
unknowns of the inversion then become the network weights $\theta$, and the gradient with respect to
$\theta$ is obtained from the model-space gradient by the chain rule. This reparameterization has
two benefits. First, the neural network tends to represent smooth and coherent functions, which
regularizes the inversion without adding an explicit penalty to equation~(\ref{eq:fwi}). Second, the
model is no longer tied to a grid, so the discretization can be refined between frequency bands
without interpolating or regridding the model, since the same weights can render the model on any
grid. This refinement is not free, because a finer grid requires querying more coordinates and thus
more computation in the network, but no information is lost or smoothed in the transfer.

However, reparameterization does not make a wave-equation solution cheaper. The cost of one
iteration is still given by equation~(\ref{eq:cost}), and the network does not change any of its cost
factors. In the following, source--receiver reciprocity and frequency-selection encoding are used to
reduce the number of solves, the latter at the price of a longer record, and domain decomposition
divides the cells of each time step among several GPUs.

\subsection{Source--receiver reciprocity}
\label{sec:recip}%
For the acoustic wave equation, the Green's function is symmetric with respect to the exchange of
its two arguments, $G(\mathbf{x}_{r},\mathbf{x}_{s}) = G(\mathbf{x}_{s},\mathbf{x}_{r})$. Therefore,
a gather recorded at one receiver from many sources is numerically identical to a gather recorded at
those many source positions from a source placed at that receiver. As a result,
equation~(\ref{eq:fwi}) can be evaluated with the roles of the sources and receivers swapped, and
the sum runs over the receivers instead of the sources.

This exchange reduces the cost whenever there are fewer receivers than sources, because the cost of
an iteration scales with the number of solves but only mildly with the number of points at which the
wavefield is recorded. Recording at a receiver only requires sampling a wavefield that has already
been computed, whereas adding a source requires an additional solve. Stationary seabed acquisition
has the largest disparity, since a few hundred nodes record tens or even hundreds of thousands of
shots, and exchanging the roles places the larger number on the inexpensive side. This practice is
standard for such data \citep{Operto2023}, and does not involve any approximation. However, the exchange
changes what a source is. Before the exchange, the modeled sources are the shot positions, which are
laid out by the vessel, often on a regular grid near the surface. After the exchange, the sources are the nodes
themselves, which lie wherever they came to rest on the seabed. Since a finite-difference solver can
inject a source only at a grid point, each node coordinate has to be rounded to the nearest grid
cell, and when two nodes fall into the same cell, only one of them is fired.

\subsection{Frequency-selection encoding}
\label{sec:encoding}%
After the exchange of sources and receivers, a wave-equation solution is still required for each source.
Source encoding removes this loop by firing the sources simultaneously, and the key question is what
happens to the contributions of the summed sources.

In conventional source encoding, the sources are summed with random weights \citep{Krebs2009,
BenHadjAli2011}, so the crosstalk between them averages out only over many iterations, and every
source has to be recorded by every receiver (\ref{app:encoding}).

\begin{figure}[htbp]
\centering
\includegraphics[width=\textwidth]{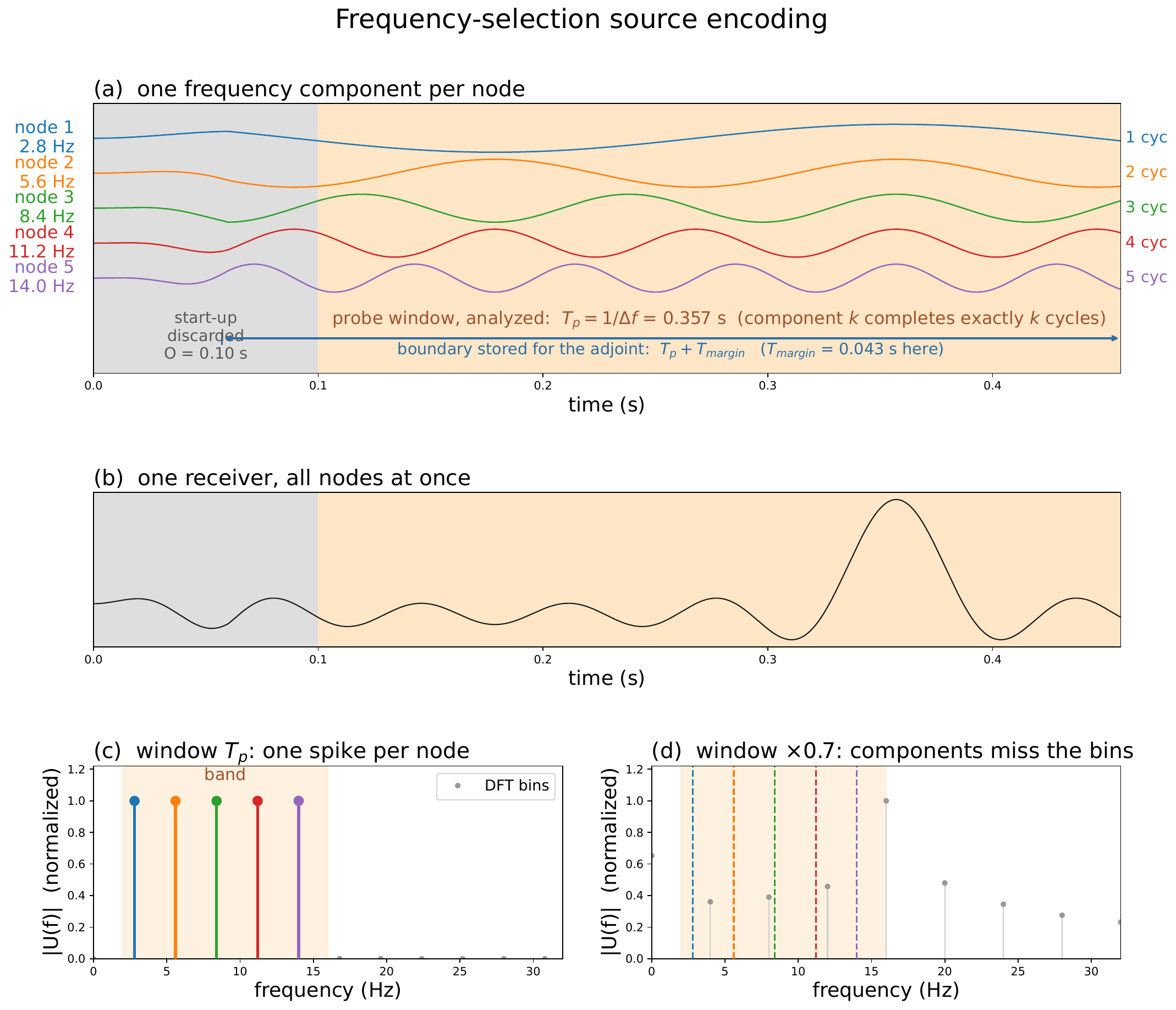}
\caption{Frequency-selection encoding, computed numerically rather than drawn. (a) Each node radiates
at one frequency component of a frequency set, (b) one receiver records their sum, (c) the DFT over the probe
window separates them exactly, and (d) a shorter window causes spectral leakage between frequency components.}
\label{fig:schematic}
\end{figure}

In frequency-selection encoding, each source is assigned its own frequency and radiates
continuously, so that the wavefield reaches a steady state after the transient has left the domain
\citep{HuangSchuster2018, Zhang2018, Tromp2019}. Let source $s$ radiate at frequency $f_{s}$. The
simulation is advanced for $n_{T}$ time steps of size $\Delta t$, and only the last $n_{p}$ samples,
which we refer to as the probe window, are analyzed. Within this window, the discrete Fourier
transform (DFT) resolves the frequencies $j/(n_{p}\Delta t)$ for the integer $j$, so a steady-state
harmonic contributes to a single frequency bin if and only if $f_{s}\,n_{p}\Delta t$ is an integer.
We write $f_{s}=k_{s}\Delta f$ with $\Delta f = 1/(n_{p}\Delta t)$ and assign a different integer
bin index $k_{s}$ to each source. Owing to the orthogonality of the discrete exponentials,
\begin{equation}
\label{eq:orth}
\frac{1}{n_{p}}\sum_{n=0}^{n_{p}-1}
      \exp\!\left(\mathrm{i}\,2\pi\,\frac{(k_{i}-k_{j})\,n}{n_{p}}\right)
= \delta_{ij},
\end{equation}
where $\delta_{ij}$ is 1 for $i=j$ and 0 otherwise, the crosstalk term in
equation~(\ref{eq:crosstalk}) then becomes identically zero. Unlike in random encoding, the
crosstalk is zero in every realization, not only on average, because the encoding weights are
orthogonal functions of time rather than random numbers. As a result, the gradient contains no
encoding variance, and the number of sources that can be summed is determined by the frequency set
rather than by the tolerance of the optimizer. Figure~\ref{fig:schematic} illustrates the four steps
of this construction.

The frequency components must satisfy an admissibility condition, which is given in
\ref{app:encoding} together with the table of observed coefficients from which every
batch is drawn.

If $N$ equally spaced frequency components span a frequency band of width $B$ hertz, which is the difference between the highest
and lowest inverted frequencies, they occupy $N-1$ intervals. Thus, their spacing is $\Delta f =
B/(N-1)$, and the probe window must be a full period of this spacing; a shorter window causes spectral leakage between frequency components (Figure~\ref{fig:schematic}d),
\begin{equation}
\label{eq:probe}
T_{p} = \frac{1}{\Delta f} = \frac{N-1}{B}.
\end{equation}
This requirement follows from the Fourier uncertainty relation rather than from any implementation
choice. According to equation~(\ref{eq:probe}), the length of the probe window increases linearly
with the number of sources simultaneously fired, and so does the number of time steps in both
forward and adjoint solves. In other words, the encoding trades $N_{\mathrm{src}}$ against $N_{t}$
in equation~(\ref{eq:cost}) rather than removing it. In addition, equation~(\ref{eq:orth}) describes
a steady state, so the record cannot start at $t=0$. The wavefield first has to cross the domain,
and the start-up transient has to leave it. We denote this fixed overhead by $O$. It is the initial
part of the record before the steady state is reached and carries no usable data. The record length
is then $T = O + (N-1)/B$.

Encoding by frequency also changes the way the data can be compared. For source $s$, let
$\mathbf{u}_{s}\in\mathbb{C}^{M_{s}}$ denote the modeled complex amplitudes at the frequency component of that
source over its $M_{s}$ receivers, and $\mathbf{d}_{s}$ the corresponding observed amplitudes.
Following \citet{Choi2011}, we replace the misfit in equation~(\ref{eq:fwi}) with the per-source
global correlation norm (GCN),
\begin{equation}
\label{eq:gcn}
J = \sum_{s=1}^{N} J_{s},
\qquad
J_{s} = 1 - \frac{\bigl|\langle \mathbf{u}_{s},\mathbf{d}_{s}\rangle\bigr|}
                 {\|\mathbf{u}_{s}\|\,\|\mathbf{d}_{s}\|},
\qquad
\langle \mathbf{a},\mathbf{b}\rangle = \sum_{m} a_{m}\,\overline{b_{m}} ,
\end{equation}
where $\|\cdot\|$ is the Euclidean norm and the overbar denotes complex conjugation. The GCN does
not change if either argument is multiplied by a nonzero complex number; for
$\alpha\in\mathbb{C}\setminus\{0\}$,
\begin{equation}
\label{eq:invariance}
\frac{\bigl|\langle \alpha\mathbf{u}_{s},\mathbf{d}_{s}\rangle\bigr|}
     {\|\alpha\mathbf{u}_{s}\|\,\|\mathbf{d}_{s}\|}
= \frac{|\alpha|\,\bigl|\langle \mathbf{u}_{s},\mathbf{d}_{s}\rangle\bigr|}
       {|\alpha|\,\|\mathbf{u}_{s}\|\,\|\mathbf{d}_{s}\|}
= \frac{\bigl|\langle \mathbf{u}_{s},\mathbf{d}_{s}\rangle\bigr|}
       {\|\mathbf{u}_{s}\|\,\|\mathbf{d}_{s}\|}.
\end{equation}
Because each source radiates exactly one frequency, a single complex number per source represents
all degrees of freedom of the wavelet at that source. Therefore, equation~(\ref{eq:invariance})
simultaneously absorbs the source spectrum, the excitation delay, which is a pure phase at a single
frequency, and any frequency-independent sensor coupling or polarity error. As a result, no wavelet
is estimated, supplied or assumed anywhere in the inversion. The price is that the relative
amplitudes between sources carry no information, since the misfit is normalized source by source. In
our implementation, the DFT over the probe window is normalized by $2/n_{p}$, and its phase is
referenced to the start of the window. Both operations multiply all receivers of a given source by
the same complex constant and are therefore absorbed by equation~(\ref{eq:invariance}). In addition,
$\mathbf{u}_{s}$ and $\mathbf{d}_{s}$ are gathered through a per-source receiver list, which
restricts the sum to the receivers actually reached by that source.

\subsection{Domain decomposition}\label{sec:dd}%
The last factor in equation~(\ref{eq:cost}) is the number of grid cells. Domain decomposition partitions the grid across $R$ devices. Each device stores and updates its assigned subdomain and exchanges boundary data with neighboring devices at every time step during forward and adjoint computations. When
the whole grid fits on one device, the decomposition can still accelerate the computation because
the work per time step is evenly divided among the devices. Whether it does so depends on the subdomain
size. Since the boundary data exchange does not shrink with the subdomain as the computation does, it costs more
than it saves on a sufficiently small grid, and the decomposition becomes slower. Once the grid no
longer fits on a single device, this question does not arise, because dividing the grid is then the
only way to solve the problem.

In practice, it is usually memory rather than computation that forces the second regime, and the
reason is the adjoint computation. The gradient correlates the forward and adjoint wavefields at
every time step, so the forward wavefield has to be available while the adjoint wavefield propagates
backward in time, and for a long 3D record the forward wavefield cannot simply be stored. Boundary
reconstruction stores the forward wavefield only on the shell of each subdomain and re-propagates it
backward in time together with the adjoint wavefield \citep{Dussaud2008}. Because the misfit in
equation~(\ref{eq:gcn}) uses only the probe window, the shell needs to be stored only for the last
\begin{equation}
\label{eq:tail}
n_{\mathrm{tail}} \;=\; \frac{T_{p} + T_{\mathrm{margin}}}{\Delta t}
                  \;=\; \frac{N-1}{B\,\Delta t} + \frac{T_{\mathrm{margin}}}{\Delta t}
\end{equation}
time steps, where $T_{\mathrm{margin}}$ is a margin before the probe window. Equation~(\ref{eq:tail}) links the second strategy to the third one, since the number of
frequency components determines the stored boundary as directly as it determines the run time. We divide the grid
only along the two horizontal axes and never along the depth. Thus, a subdomain contains $n_{z}\times
n_{y}/R_{y}\times n_{x}/R_{x}$ cells with $R = R_{y}R_{x}$, and its shell contains
\begin{equation}
\label{eq:shell}
A_{\mathrm{shell}}(R) \;=\; 2\left(
   \frac{n_{z}n_{y}}{R_{y}} + \frac{n_{z}n_{x}}{R_{x}}
   + \frac{n_{y}n_{x}}{R_{y}R_{x}}\right)
\end{equation}
cells. Only the third term decreases with the full factor $1/R$, while the two lateral-face terms
decrease only with $1/R_{y}$ or $1/R_{x}$. We discuss the consequences for the peak device memory in
Section~\ref{sec:discussion}.
\section{Results}
\label{sec:results}
In this section, we first test the proposed workflow on the 3D SEG/EAGE Overthrust model, for which
the true model is known, and then apply it to the Gorgon OBN field data.

\subsection{Synthetic example}
\label{sec:synth}

The 3D SEG/EAGE Overthrust model is used for the synthetic test. The model has
$187\times801\times801$ grid points with a spacing of 25~m, covering $20\times20\times4.65$~km, and
its velocity ranges from 2179 to 6000~m~s$^{-1}$. The starting model is linear in depth,
$v(z)=2800+0.722\,z$, where $v$ is in meters per second and $z$ is in meters, and it shares no
structure with the true model.

\begin{figure}[htbp]
\centering
\includegraphics[width=\textwidth]{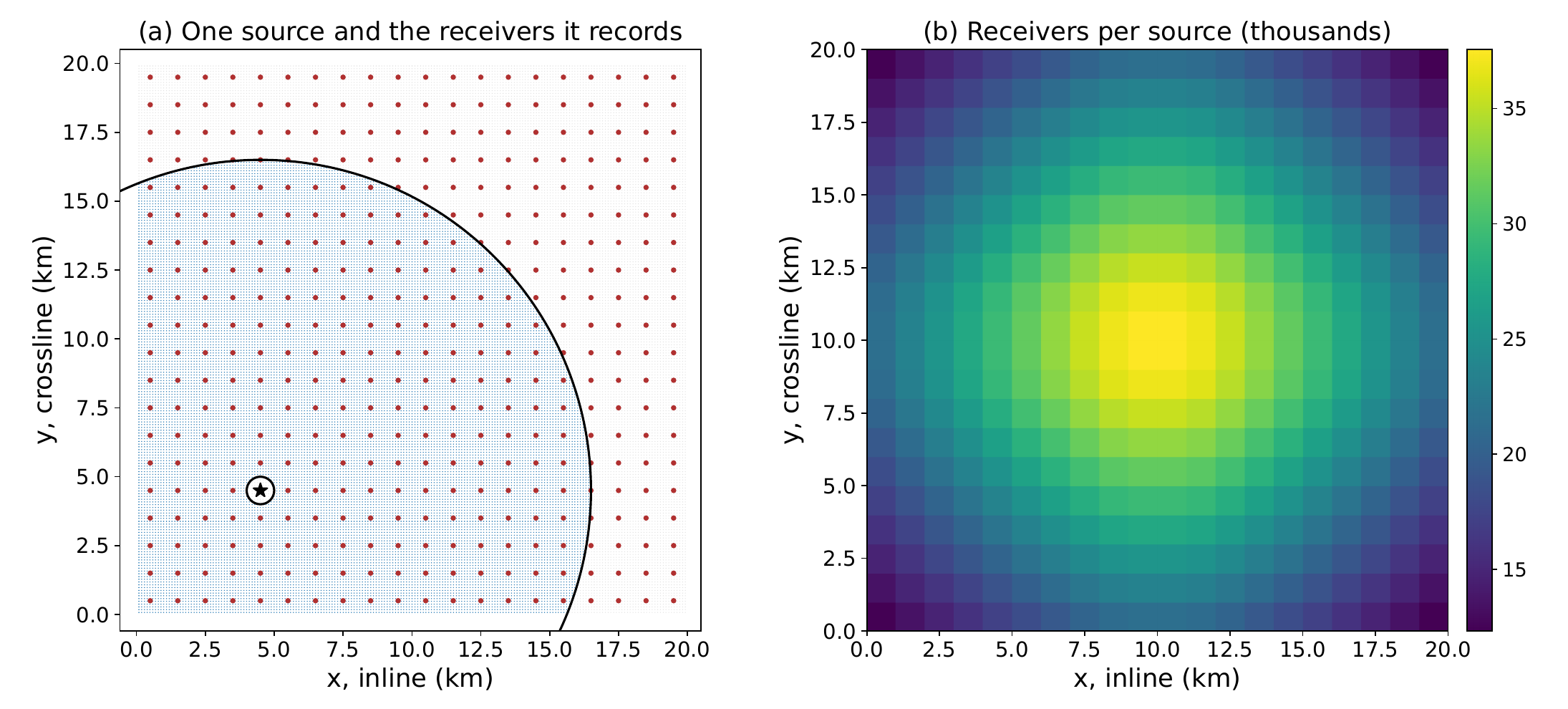}
\caption{Acquisition geometry of the Overthrust example. (a) The 400 sources and the $199\times199$
receivers, where one source is marked by a star and the receivers it records, between 0.5 and 12~km
offset, are shown in blue. (b) The number of receivers per source.}
\label{fig:ovtacq}
\end{figure}

The acquisition consists of 400 sources on a 1~km grid and $199\times199=39{,}601$ receivers on a
100~m grid, all located at the surface with a free surface above them. However, each source is
recorded only by the receivers between 0.5 and 12~km from it, using an offset template that moves
with the source. This geometry keeps $9{,}823{,}472$ source--receiver pairs, which is 62.0\% of the
full grid. The layout is shown in Figure~\ref{fig:ovtacq}a, and the number of receivers left to each source is shown in Figure~\ref{fig:ovtacq}b. Conventional encoding can still be applied to such a
geometry, but the sources summed in a batch no longer share the same receivers. As a result, the
encoded observed data lack contributions that are present in the encoded modeled data, and this
mismatch adds crosstalk noise to the gradient and reduces the accuracy of the result. In contrast,
frequency selection carries one coefficient per source--receiver pair and masks the pairs
individually, so the same geometry does not introduce crosstalk.

\begin{figure}[htbp]
\centering
\includegraphics[width=\textwidth]{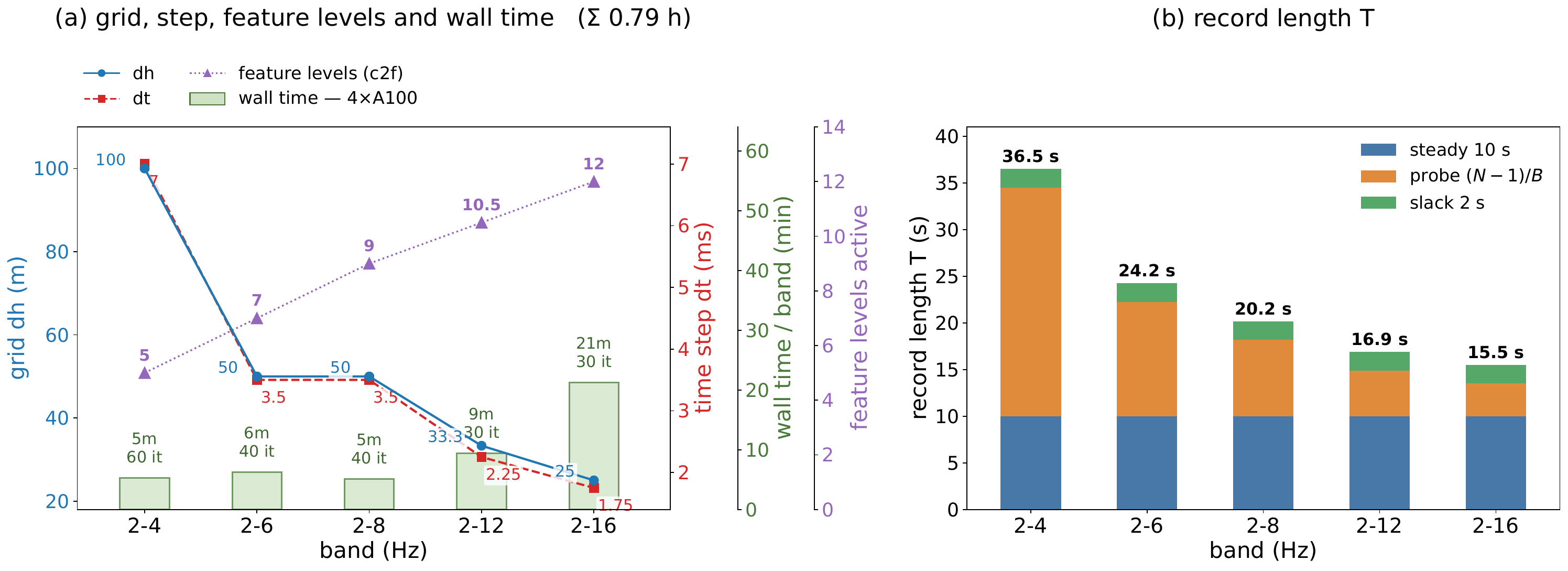}
\caption{Computational cost of the Overthrust cascade. (a) Grid spacing, time step, number of active
feature levels and wall-clock time of each band, with the number of iterations labeled on each bar.
(b) The record length of each band, split into steady state, probe window and slack.}
\label{fig:ovtcost}
\end{figure}

The inversion uses a cascade of five cumulative frequency bands, 2 to 4, 6, 8, 12 and 16~Hz. The
grid spacings of the five bands are 100, 50, 50, 33.3 and 25~m, the time steps are 7, 3.5, 3.5, 2.25
and 1.75~ms, and the numbers of iterations are 60, 40, 40, 30 and 30, respectively. Each band uses a
set of $N=50$ frequency components, the lowest of which is at 2~Hz. The 400 sources are divided into eight pools of
50 sources, and one pool is fired per iteration, with the assignment of frequency components to sources redrawn
each time. The probe window follows equation~(\ref{eq:probe}) exactly. With $N-1=49$ intervals, the
windows are 24.5, 12.25, 8.17, 4.90 and 3.50~s, and the band edges are shifted by up to 0.04~Hz from
their nominal values, for instance to 1.9592 to 5.9592~Hz in the second band, because the frequency components have
to fall on integer DFT bins. The start-up overhead consists of 10~s of propagation and 2~s of slack
in every band, so $O=12$~s, and the record lengths are 36.51, 24.25, 20.16, 16.90 and 15.50~s. These
five values are equal to $O+(N-1)/B$ to the stated precision in every band. This shows that the
record length follows directly from equation~(\ref{eq:probe}) and the fixed overhead, independently
of the survey, the velocity model and the band schedule, which all differ from those of the field
example in Section~\ref{sec:field}. Figure~\ref{fig:ovtcost}b shows this decomposition of the record
length band by band, where the sum of the two fixed parts remains 12~s in all five bands.

The misfit is the GCN in equation~(\ref{eq:gcn}), so no wavelet is estimated. The velocity is
parameterized as in equation~(\ref{eq:inr}), where the network output is scaled by 500~m~s$^{-1}$
and added to the linear starting model as a perturbation. We use the same network as in the field
example, which consists of an anisotropic hash encoding \citep{WangAniso2026} followed by a
sinusoidal network. The hash encoding has 16 levels with two features per level and a table of
$2^{22}$ entries, and its cells are about 3.5 times coarser laterally than vertically. The
sinusoidal network has a width of 256, with an input layer and two hidden layers. The Adam optimizer
with a learning rate of $10^{-4}$ is used throughout the cascade, and the hash levels are activated
progressively from two to twelve across the cascade rather than all at once \citep{WangC2F2026}. The
wave equation is solved by a fourth-order acoustic solver with a free surface, convolutional
perfectly matched layers (CPML) and int8 boundary storage, on four NVIDIA A100 GPUs with 80~GB of
memory each in a $2\times2$ decomposition. The computational cost is summarized in
Figure~\ref{fig:ovtcost}a. One iteration takes 5.2, 9.2, 7.6, 18.4 and 41.5~s in the five bands,
respectively, with 2.4 to 28.1~GB of memory resident on each device, and the 200 iterations take 47
minutes in total, which is about 3.1 GPU hours.

\begin{figure}[htbp]
\centering
\includegraphics[width=\textwidth]{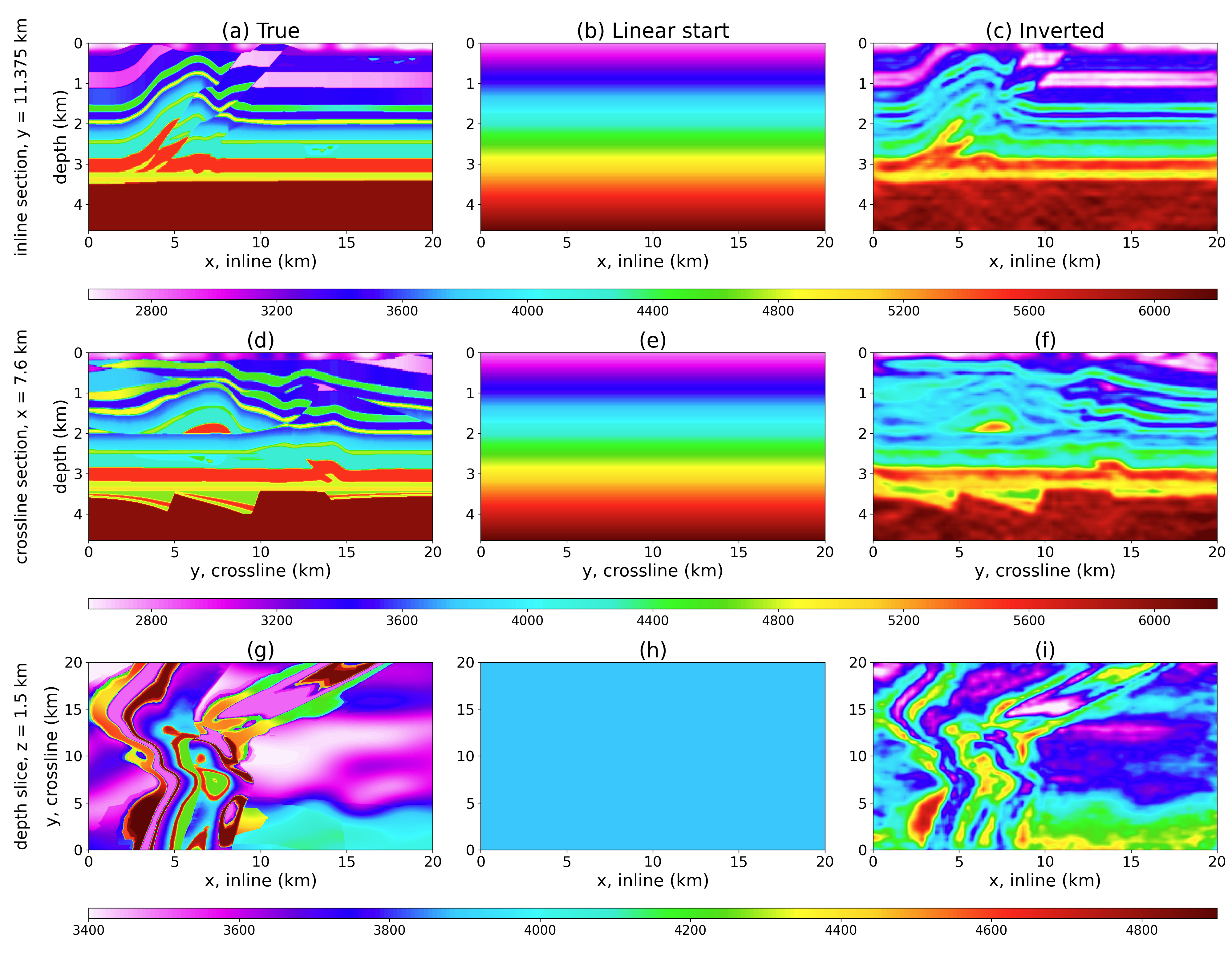}
\caption{3D Overthrust model at the end of the cascade. (a)--(c) An inline section, (d)--(f) a
crossline section and (g)--(i) the depth slice at 1.5~km, each showing the true model, the linear
starting model and the inverted model. The color scales are fixed and shared by the three columns.}
\label{fig:ovt}
\end{figure}

\begin{figure}[htbp]
\centering
\includegraphics[width=\textwidth]{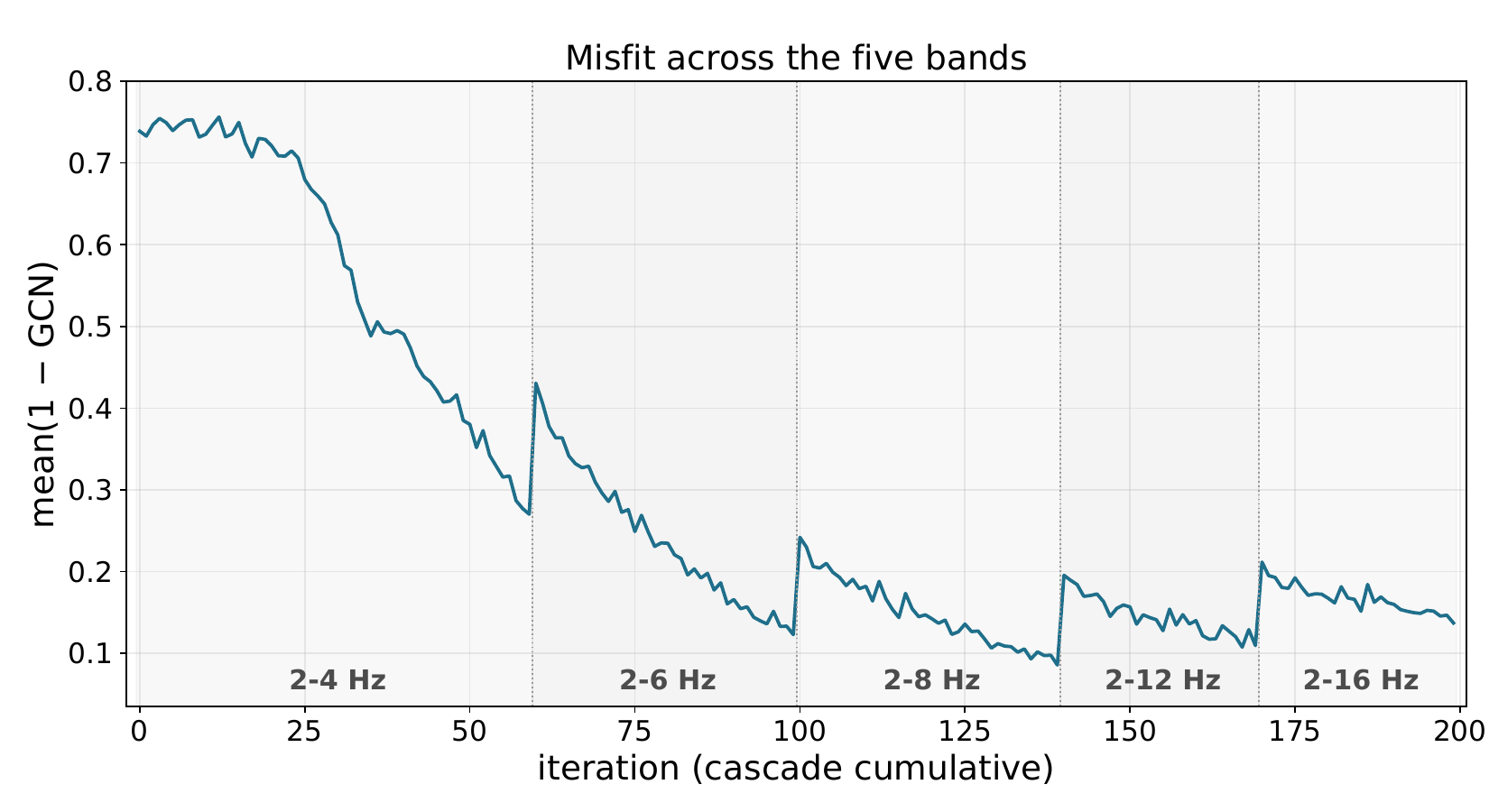}
\caption{Misfit curve over the 200 iterations. Since each band adds new frequencies, the misfit is not
comparable across bands and increases at the start of each band.}
\label{fig:ovtloss}
\end{figure}

The inverted model is shown in Figures~\ref{fig:ovt}c, f and i, together with the true model
(Figures~\ref{fig:ovt}a, d and g) and the starting model. The starting model
(Figures~\ref{fig:ovt}b, e and h) has no lateral variation, so its depth slice has a single uniform
color. Starting from this model, the inversion recovers the thrust sheets, the shallow channel, the
low-velocity layer, and the high-velocity layer at 3~km. The model error against the true model
decreases from 454 to 215~m~s$^{-1}$ in the whole volume. Above 4~km, the smallest improvement is
between 1 and 2~km, which lies below the low-velocity layer and thus in the shadow zone that this
layer creates for the diving waves. Below 4~km, where the linear starting model is already close to
the true velocity, the error decreases from 161 to 133~m~s$^{-1}$. The misfit in
equation~(\ref{eq:gcn}) decreases from 0.739 to 0.137 (Figure~\ref{fig:ovtloss}). Note that the
misfit increases at the start of each band because new frequencies are added, rather than because
the model becomes worse.

\begin{figure}[htbp]
\centering
\includegraphics[width=\textwidth]{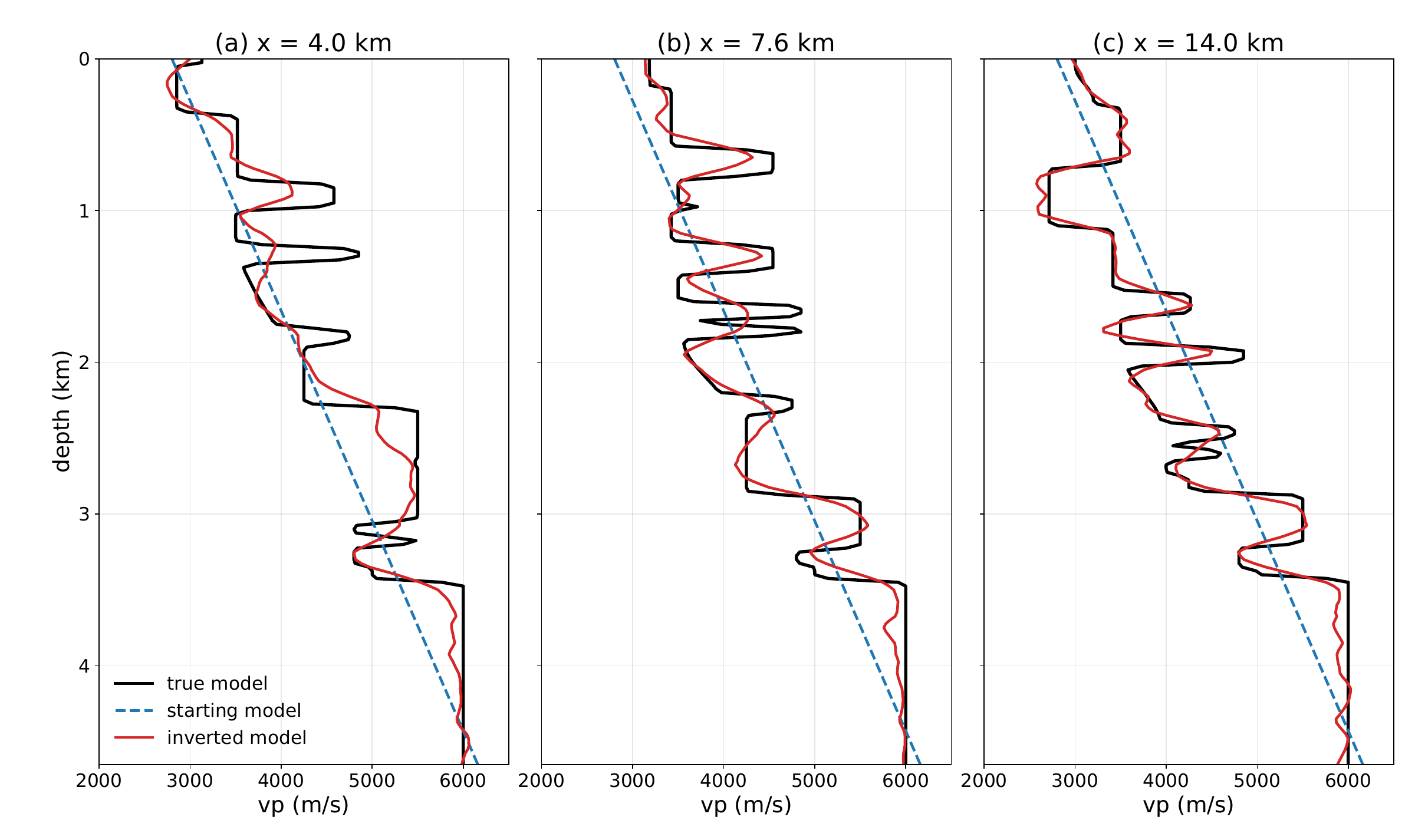}
\caption{Vertical velocity profiles of the Overthrust example at (a) $x=4.0$~km, (b) $x=7.6$~km and
(c) $x=14.0$~km on the inline section ($y=11.375$~km) in Figure~\ref{fig:ovt}. The black solid,
blue dashed and red solid lines are the true, starting and inverted models, respectively.}
\label{fig:ovtprof}
\end{figure}

Since the velocity values are difficult to read from the color plots, we also compare the vertical
profiles of the true, starting and inverted models at $x=4.0$, 7.6 and 14.0~km on the inline
section in Figures~\ref{fig:ovt}a--c (Figure~\ref{fig:ovtprof}). The profile at $x=7.6$~km also
lies on the crossline section in Figures~\ref{fig:ovt}d--f. As shown in Figure~\ref{fig:ovtprof},
the inverted profiles follow the main velocity changes of the true model, such as the
low-velocity layer between 0.7 and 1.1~km at $x=14.0$~km and the high-velocity layer at about
3~km at $x=7.6$ and 14.0~km. In contrast, the thin high-velocity layers above 2~km at $x=4.0$~km
are recovered with lower velocities than in the true model. Compared with the starting model, the
root-mean-square error along the three profiles decreases from 480, 478 and 460~m~s$^{-1}$ to 262,
229 and 158~m~s$^{-1}$, respectively.

\subsection{Field example}
\label{sec:field}

\begin{figure}[htbp]
\centering
\includegraphics[width=\textwidth]{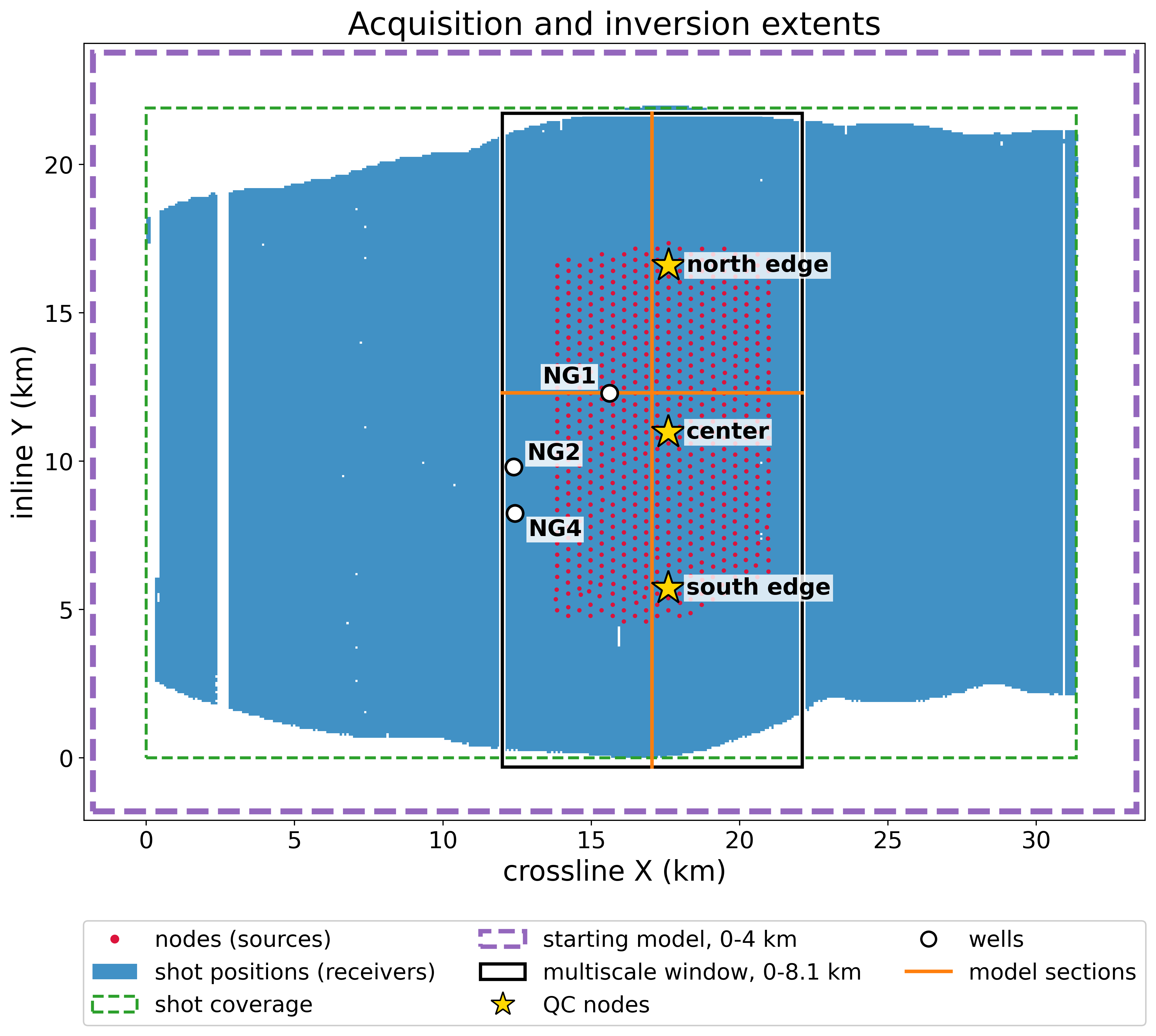}
\caption{Acquisition geometry and inversion range of the Gorgon survey. The red dots are the node
positions as deployed, which act as sources, and the blue cells are the shot positions on the 75~m
grid, which act as receivers. The green dashed box bounds the shots, the purple dashed box is the
modeling box over which the starting model was inverted down to 4~km depth, and the black solid box
is the window of the multiscale inversion down to 8.1~km depth. The white circles are the wells North
Gorgon~1, 2 and~4, where wells 2 and~4 constrain the starting model and well~1 is withheld for
validation. The gold stars are the nodes used in Figures~\ref{fig:startqc} and~\ref{fig:gather}, and
the orange lines are the sections shown in Figure~\ref{fig:final}.}
\label{fig:cov}
\end{figure}

The field data example uses the Gorgon 3D OBN survey. As shown in Figure~\ref{fig:cov}, the red dots
are the nodes, which act as sources in the modeling, the blue cells are the shot positions, which
act as receivers, and the white circles are the three wells used in this study, North Gorgon~1, 2
and~4. The nodes were deployed along 20 inline lines with a spacing of 375~m, nominally every 375~m
along each line, and the alternate lines are offset by 187.5~m. The actual node positions deviate from
this pattern by 4~m at the median and by at most 157~m, and 18 node pairs lie within 5~m of each
other. The node patch covers $7.2\times12.75$~km, while the shots cover a much larger area of
$31.35\times21.90$~km (green dashed box). When the traces are grouped by receiver position, there are 670 node positions throughout the
survey, 664 of which recorded shots inside the window used below, and these 664 nodes are the
sources of the inversion. The same dataset has been inverted using frequency-domain FWI with a direct
solver \citep{Operto2023}, providing a useful comparison. In contrast to our time-domain
approach, which computes many inexpensive time steps, that approach solves the wave equation exactly
at a few frequencies.

The inversion consists of two stages with different extents, both of which are marked in
Figure~\ref{fig:cov}. The starting model was inverted over the entire modeling box down to 4~km depth
(purple dashed box). The subsequent multiscale inversion extends to 8.1~km depth in a window (black
solid box) that spans crossline 12.0 to 22.1~km and the full inline extent. This window covers about
25\% of the modeling box by area and contains the entire node patch. Except for the construction of
the starting model, all results in the following refer to this window.

The source--receiver reciprocity makes this geometry affordable. The survey fired $423{,}677$ shots,
which occupy $106{,}615$ of the $159{,}929$ surface cells (66.7\%) of the modeling box on the 75~m
grid. In conventional modeling, each shot would require its own simulation. After the exchange of
sources and receivers, the shots become receivers, which are sampled from the wavefield of a node at
no extra cost, so the number of simulations is reduced to the number of nodes (664).

\begin{figure}[htbp]
\centering
\includegraphics[width=\textwidth]{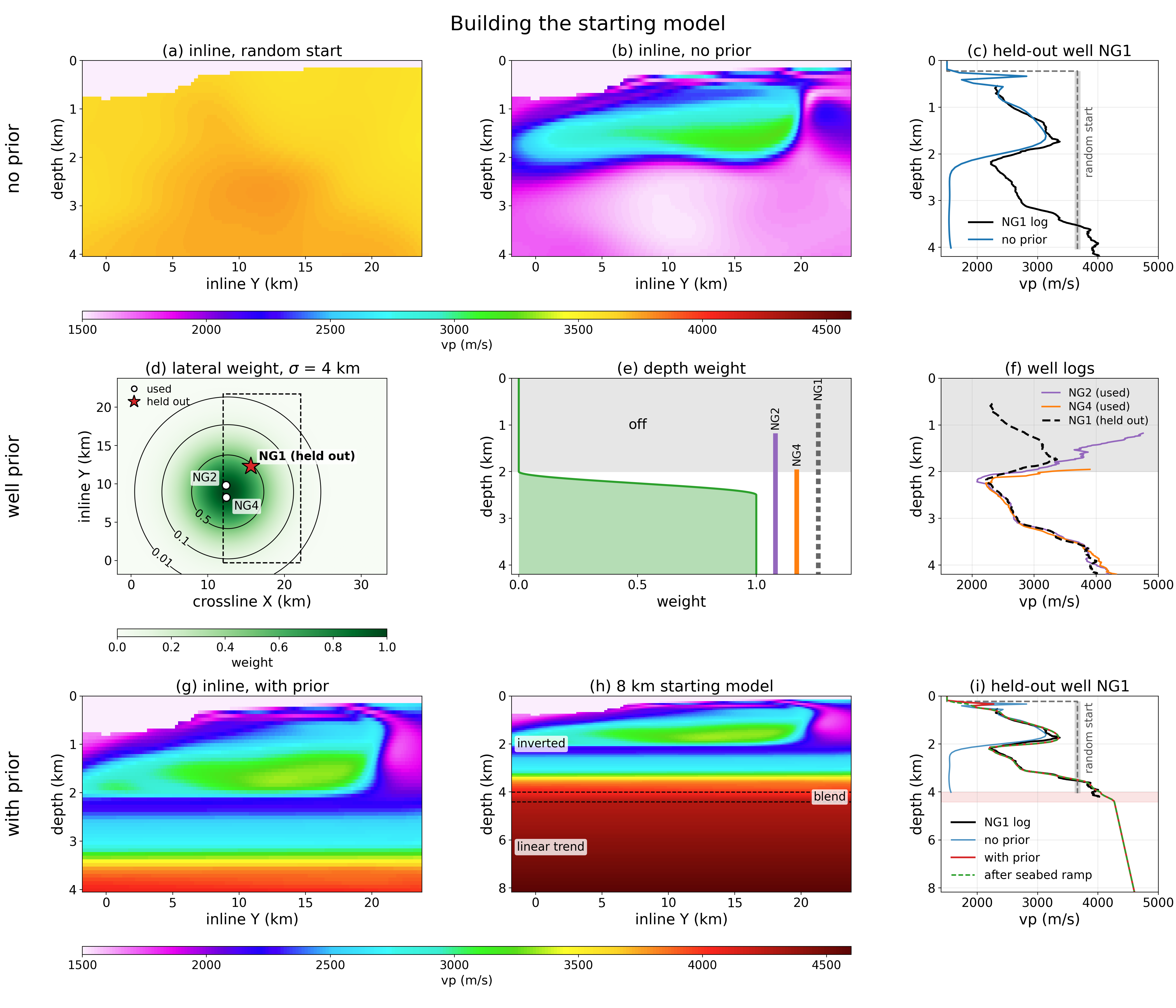}
\caption{Construction of the starting model. (a) The random start rendered by the untrained network
on an inline section. (b) and (c) The inversion from the random start without the well prior, shown
on the same inline section and as the profile at the North Gorgon~1 well. (d)--(f) The well prior,
including its lateral weight, its depth weight with the depth range of each log, and the logs.
(g)--(i) The inversion with the prior, the 8~km model built from it, and the profiles at North
Gorgon~1, where the green dashed line is the starting model after the ramp below the seabed. North
Gorgon~1 (red star) is withheld and used only for comparison, and it enters neither inversion; the
prior uses North Gorgon~2 and~4 (white circles). The gray dashed lines in (c) and (i) show the mean
velocity of the random start below the seabed, with one standard deviation shaded. The dashed
boxes mark the window of the multiscale inversion.}
\label{fig:startbuild}
\end{figure}

\begin{figure}[htbp]
\centering
\includegraphics[width=\textwidth]{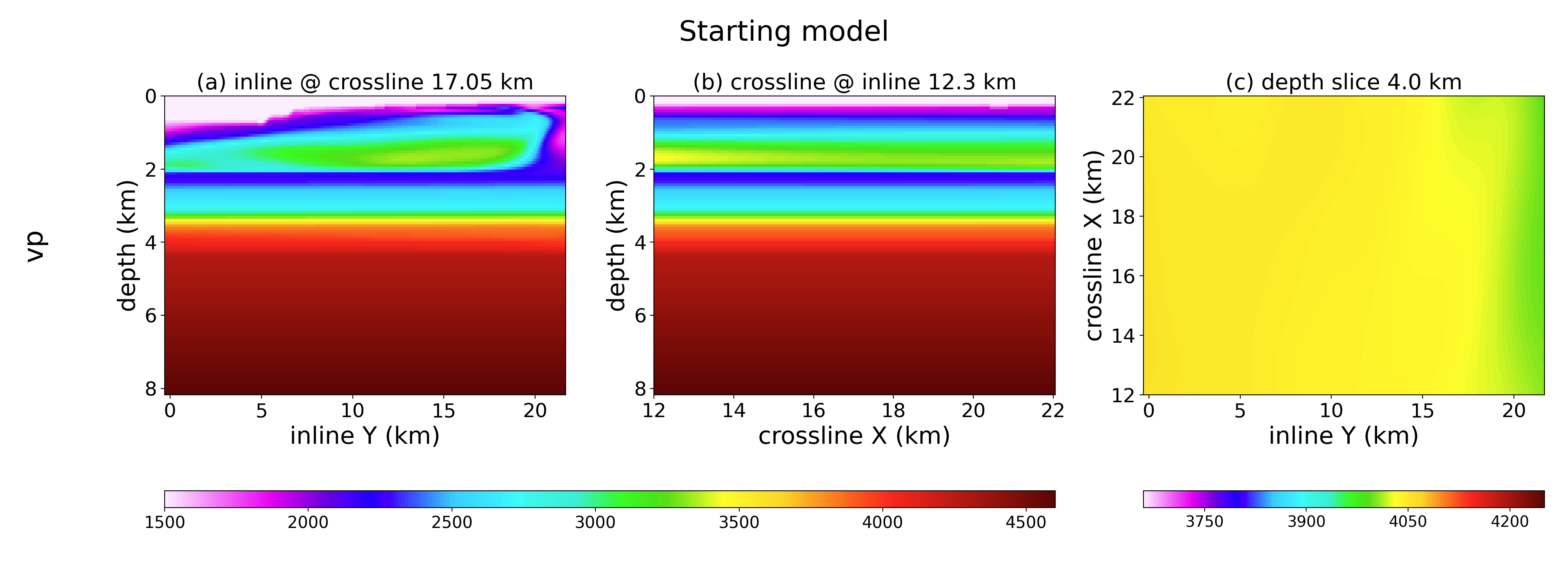}
\caption{Starting model of the multiscale inversion on the same three cuts as in
Figure~\ref{fig:final}: (a) the inline section, (b) the crossline section and (c) the depth slice at
4.0~km, with the same color scales.}
\label{fig:start}
\end{figure}

The starting model of the multiscale inversion was also built by implicit inversion, so no
traveltime tomogram is used in the workflow (Figure~\ref{fig:startbuild}). A SIREN with random initial
weights (Figure~\ref{fig:startbuild}a) was inverted with the 2 to 4~Hz band of the whole survey down to
4~km depth. The result follows the withheld North Gorgon~1 log down to about 2~km, with an RMS
difference of 66~m~s$^{-1}$ (2.5\%) between 0.55 and 1.5~km, but collapses toward the water velocity
below (Figures~\ref{fig:startbuild}b and c). This depth range lies in the null space of the data,
because no diving wave turns between 1.74 and 3.42~km. Repeating the inversion with a well prior from
the North Gorgon~2 and 4 logs below 2~km (Figures~\ref{fig:startbuild}d--f) reduces the RMS difference
from the withheld log between 0.5 and 4~km from 1180 to 87~m~s$^{-1}$ (Figures~\ref{fig:startbuild}g
and i). The model was then extended to 8~km with a linear trend (Figure~\ref{fig:startbuild}h), and the
uppermost 150~m below the seabed was replaced by a ramp, which gives the starting model in
Figure~\ref{fig:start}. The details of these steps are given in \ref{app:start}.

\ref{app:qc} shows the observed data as constant-time slices and compares them with the
data computed through the starting model at three nodes at the north edge, the center and the south
edge of one crossline (Figure~\ref{fig:cov}).

For the multiscale inversion, equation~(\ref{eq:inr}) is used as an update to the starting model,
with $\mu(\mathbf{x})$ the starting model itself and $\sigma=500$~m~s$^{-1}$, and $f_{\theta}$ is an
anisotropic hash encoding followed by a sinusoidal network (\ref{app:encoding}).

\begin{figure}[htbp]
\centering
\includegraphics[width=\textwidth]{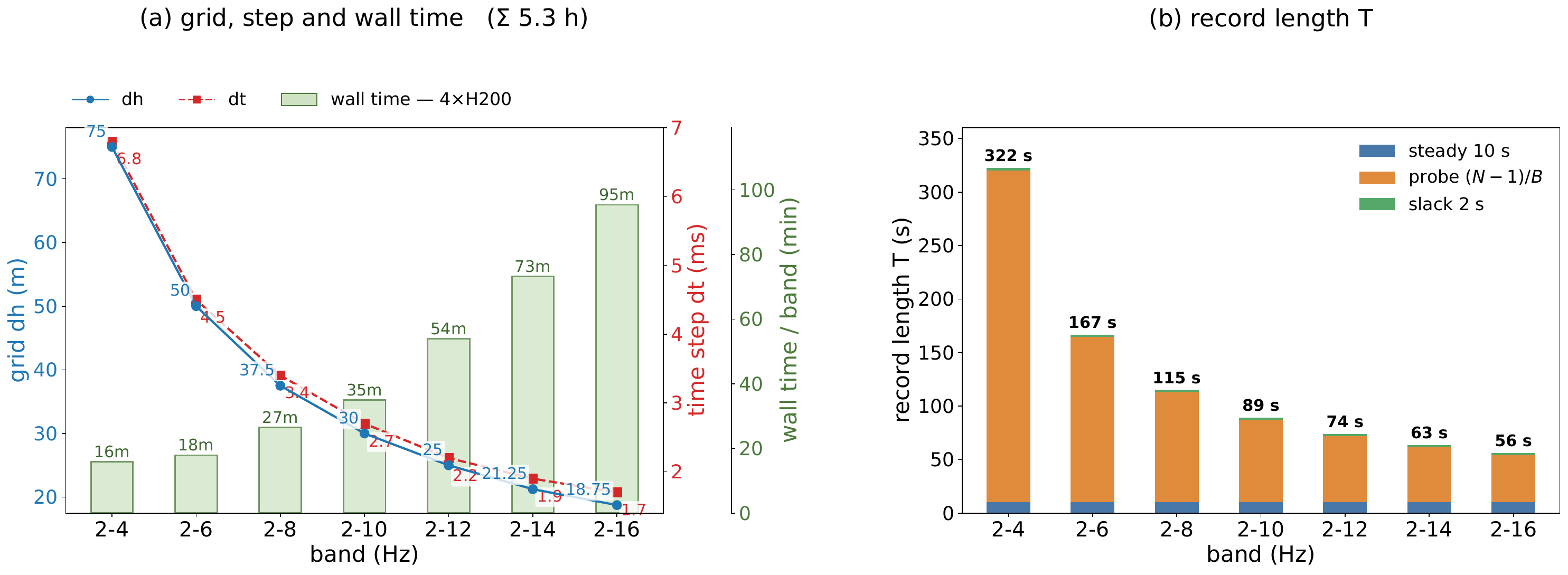}
\caption{Computational cost of the field data inversion. (a) Grid spacing, time step and wall-clock
time of each band. (b) The record length of each band, split into steady state, probe window and
slack.}
\label{fig:cost}
\end{figure}

The inversion uses seven frequency bands from 2 to 4~Hz up to 2 to 16~Hz, with 615 frequency components in every
band and 30 iterations per band. The network weights and the optimizer state at the end of each band
are used as the starting point of the next band, so each band continues from the previous model. The grid spacing decreases as the maximum frequency increases, from 75~m
($109\times294\times135$ cells) at 2 to 4~Hz to 18.75~m ($436\times1176\times540$ cells) at 2 to
16~Hz. Because the model is represented by the network, it is rendered directly on each new grid
without interpolation. Depending on the band, the 664 nodes fall into 650 to 652 distinct grid
cells. Only one node per cell is fired, and 615 of them are drawn in each iteration. All bands were
run on four NVIDIA H200 GPUs with 141~GB of memory each in a $2\times2$ decomposition. The peak
memory of the two highest bands is 84.89 and 101.56~GB per GPU, respectively, which would not fit on
an 80~GB GPU.  The grid spacing, time step and wall-clock time of each band are given in
Figure~\ref{fig:cost}a, and the record length of each band in Figure~\ref{fig:cost}b.

Since all bands ran on the same hardware, their wall-clock times can be summed directly. The
iterations of the seven bands take 5.30 hours in total, from 15.9 minutes at 2 to 4~Hz to 95.4
minutes at 2 to 16~Hz, and the whole run, including the construction of the coefficient tables at
the start of each band, takes 6.0 hours. The peak memory increases from 16.9 to 101.6~GB per GPU
across the cascade.

\begin{figure}[htbp]
\centering
\includegraphics[width=\textwidth]{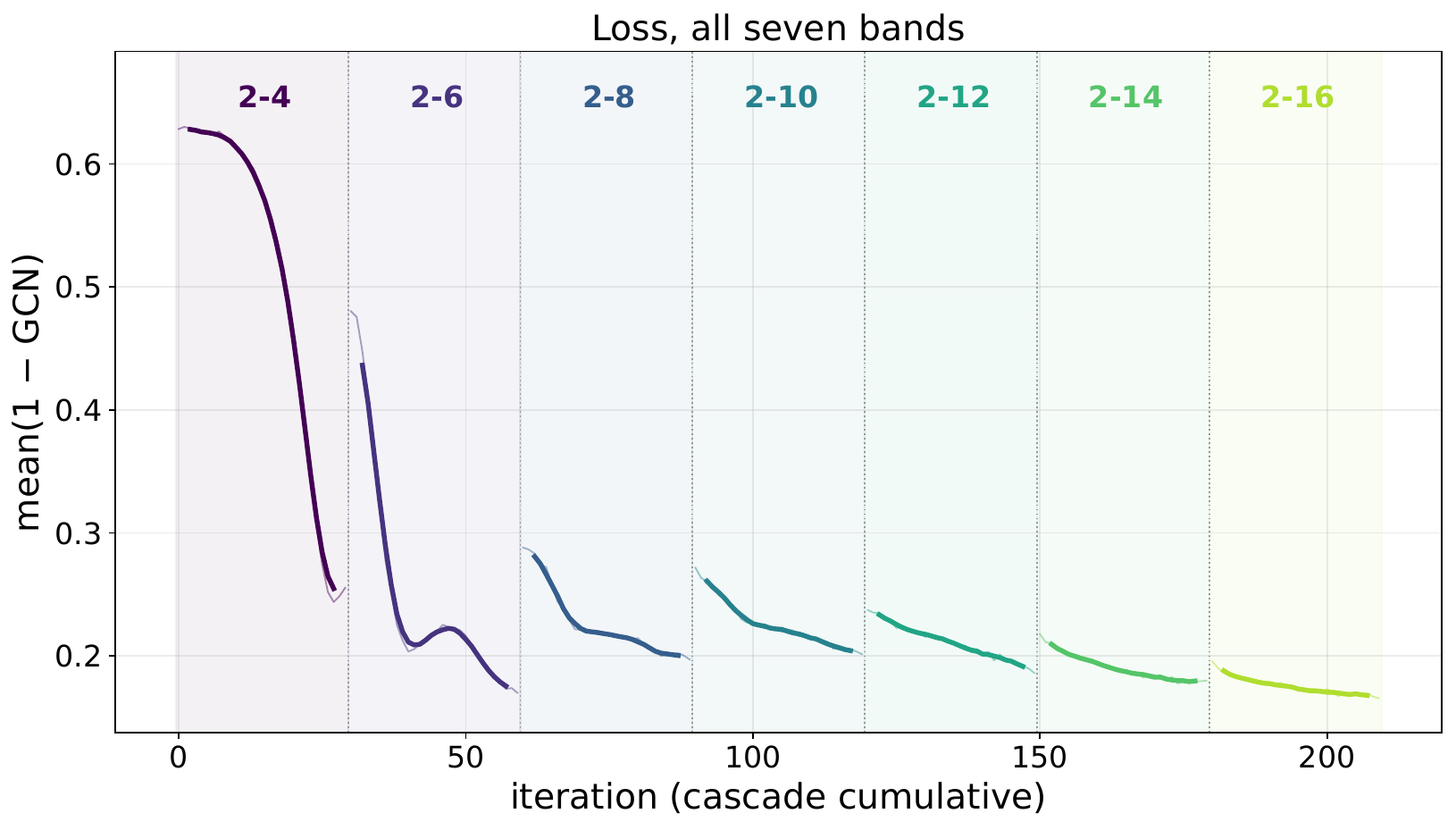}
\caption{Misfit curves of the seven bands. The scatter comes from drawing a different set of 615 nodes
in each iteration, so only the trend within each band is meaningful.}
\label{fig:loss}
\end{figure}

As shown in Figure~\ref{fig:loss}, the misfit decreases in every band, and from the 2 to 6~Hz band
onward the reduction becomes steadily smaller as the band widens.

\begin{figure}[htbp]
\centering
\includegraphics[width=\textwidth]{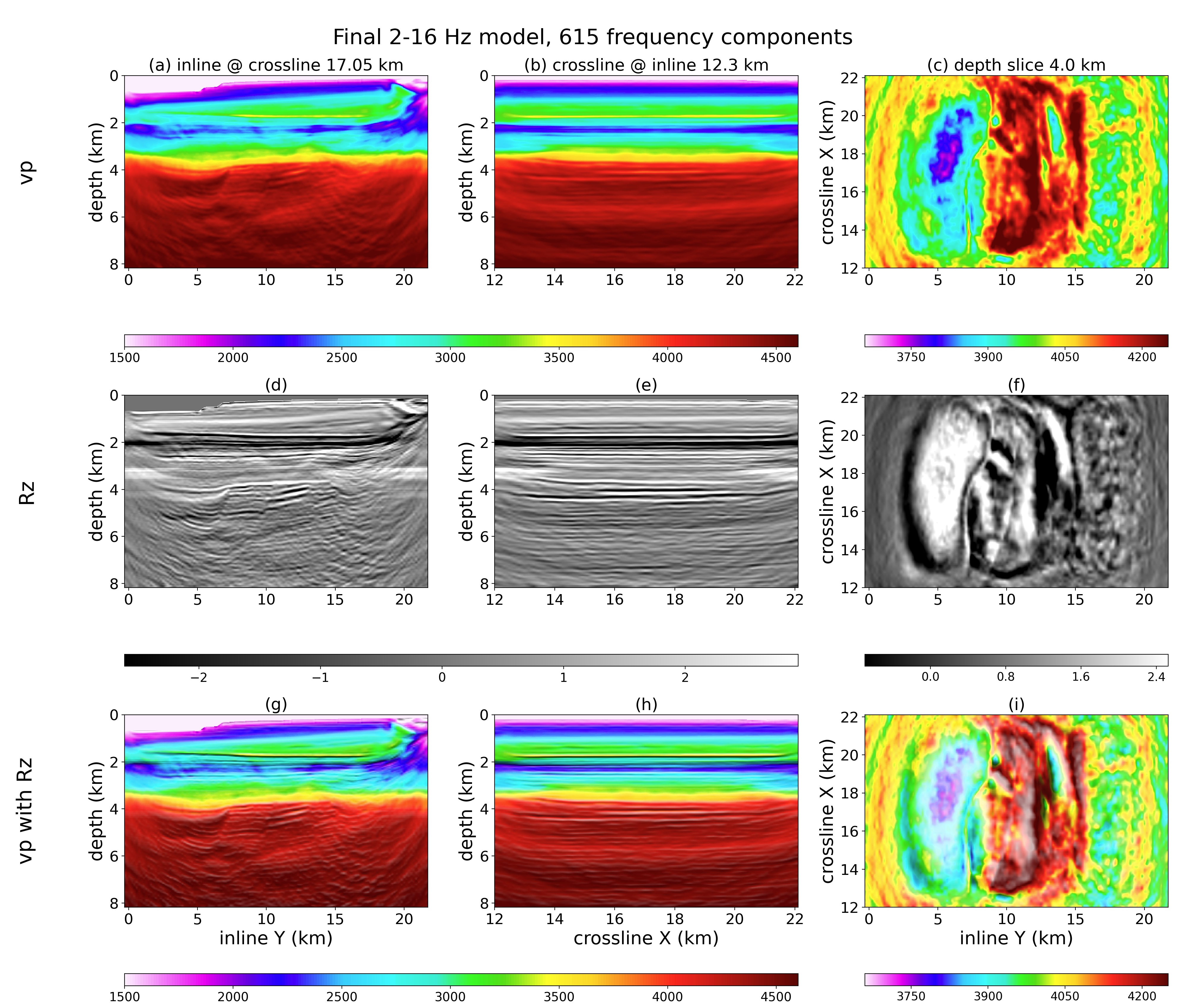}
\caption{Final model at 2 to 16~Hz. The columns show the inline section at crossline 17.05~km, the
crossline section at inline 12.3~km and the depth slice at 4.0~km, and the rows show (a)--(c) the
velocity, (d)--(f) the vertical velocity derivative $R_{z}$ in equation~(\ref{eq:rz}), and (g)--(i)
the two overlaid. }
\label{fig:final}
\end{figure}

The final model at 2 to 16~Hz is shown in Figure~\ref{fig:final} on three orthogonal cuts, together
with the vertical derivative of its velocity,
\begin{equation}
\label{eq:rz}
R_{z} \;=\; \frac{\partial v}{\partial z},
\end{equation}
in s$^{-1}$, which is positive where the velocity increases with depth. The velocity model
(Figures~\ref{fig:final}a--c) contains the seabed, the low-velocity interval between 1.8 and 2.5~km
and the top of the fast section near 3.5~km. $R_{z}$ in equation~(\ref{eq:rz})
(Figures~\ref{fig:final}d--f) shows continuous layering between 3.5 and 6~km, which becomes weaker
and less continuous below, and it separates the events in the 2 to 3~km interval.
Figures~\ref{fig:final}g--i overlay the two. Compared with the starting model in
Figure~\ref{fig:start}, which is close to one-dimensional below 2~km, the inversion adds the lateral
structures and the layering below this depth.

\begin{figure}[htbp]
\centering
\includegraphics[width=0.85\textwidth]{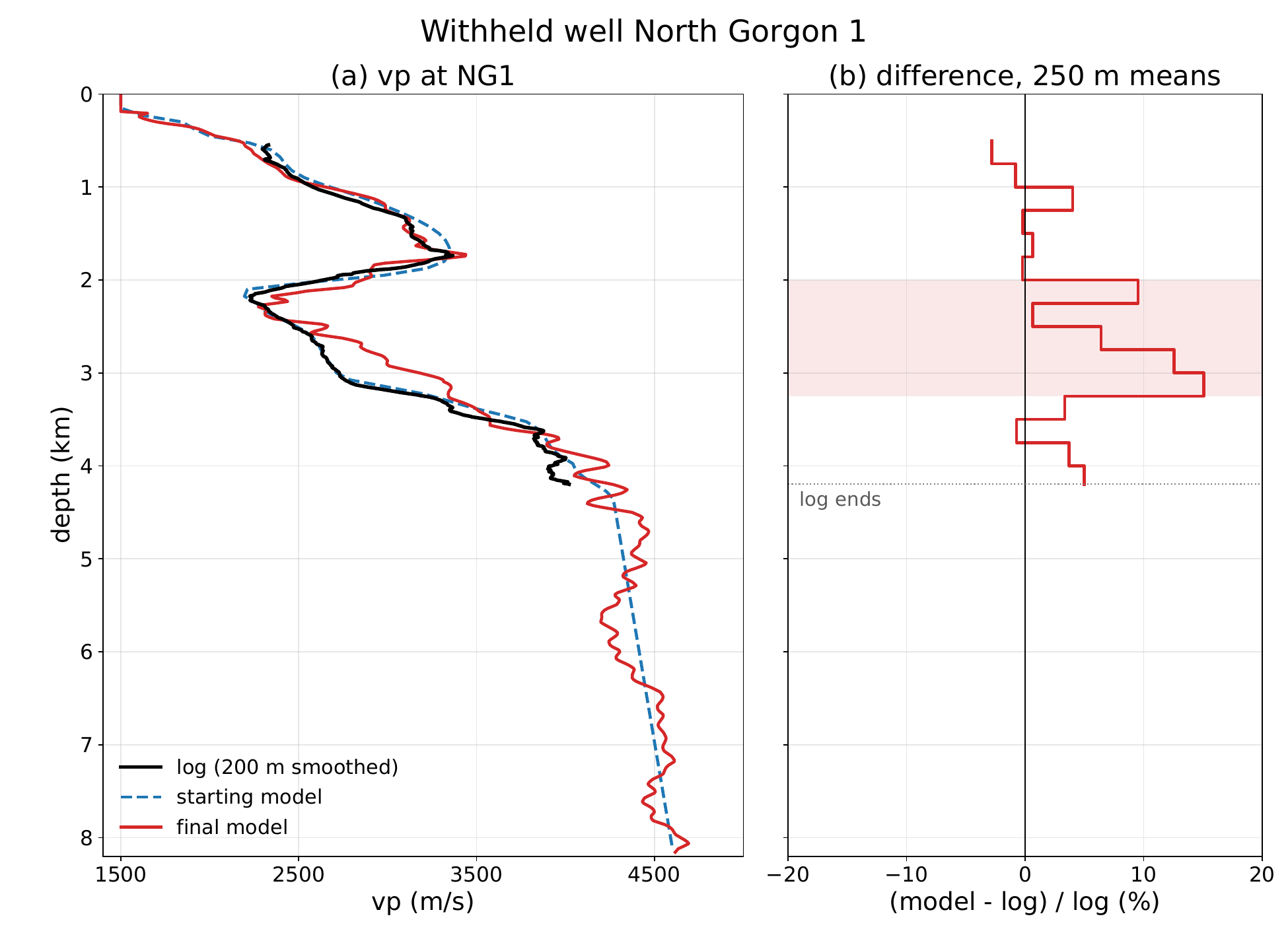}
\caption{Comparison at the withheld well North Gorgon~1. (a) The log smoothed over 200~m, the starting
model and the final model. (b) The relative difference between the final model and the log, averaged
over 250~m intervals, where the shaded band marks 2.0 to 3.25~km.}
\label{fig:ng1}
\end{figure}

The withheld well provides the only independent check on the velocity values themselves
(Figure~\ref{fig:ng1}a). Note that the sonic log measures the vertical velocity, whereas the diving
waves that drive the inversion travel mainly horizontally. Therefore, where the section is
anisotropic, the inverted velocity is expected to be somewhat higher than the log. The final model
agrees with the log except in the 2.0 to 3.25~km interval, which includes the low-velocity interval
and the section below it down to the velocity step at 3.2~km in the log (Figure~\ref{fig:ng1}b). In
this interval, the inverted velocity is higher than the log, although the starting model was close
to the log there.

\begin{figure}[htbp]
\centering
\includegraphics[width=\textwidth]{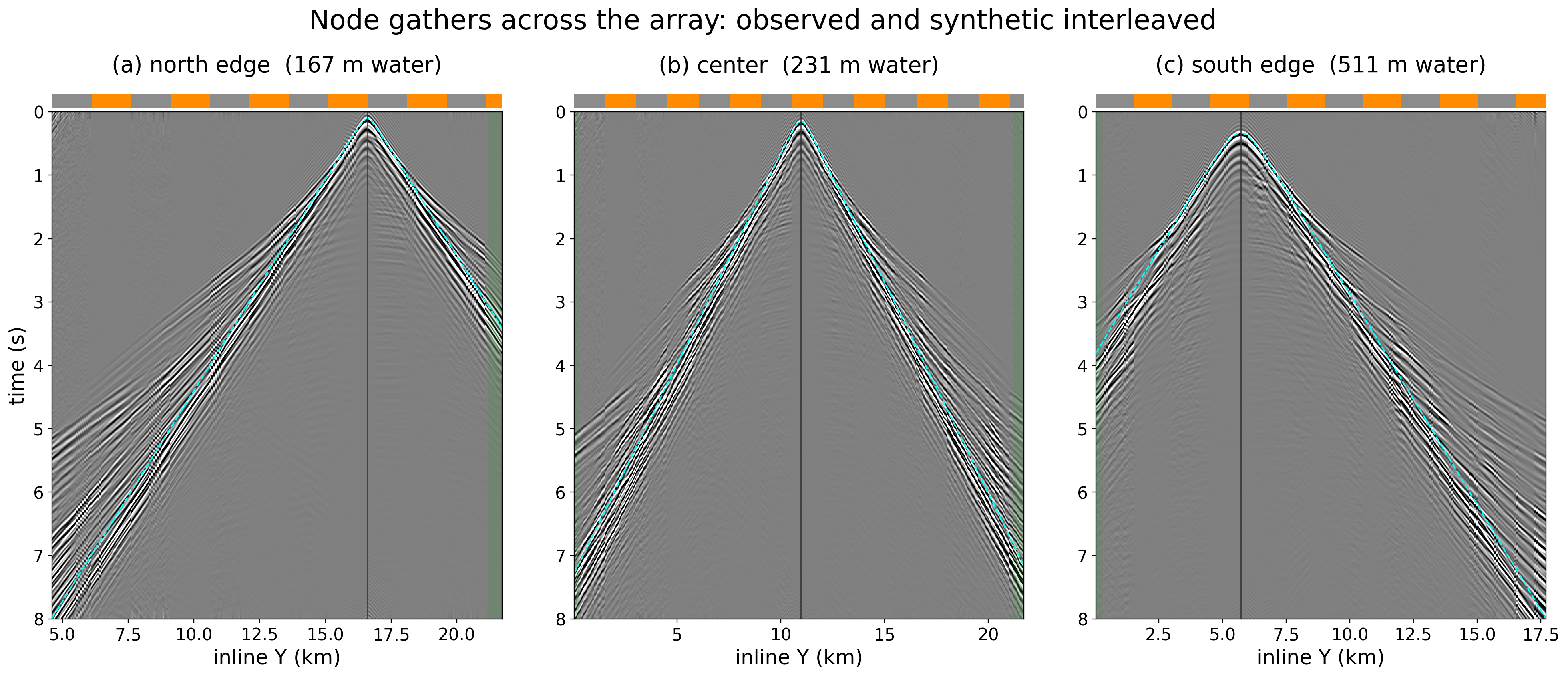}
\caption{Inline gathers at (a) the north-edge, (b) the center and (c) the south-edge nodes, out to
12~km offset at 2 to 16~Hz, with the observed and synthetic data interleaved in blocks of 40 traces.
The ribbon above each panel marks the observed (gray) and synthetic (orange) blocks. The cyan dashed
curve is the direct water wave at $1500$~m~s$^{-1}$, and the green shading marks the traces whose receivers lie in the absorbing layer at the edges of the model grid, where the synthetic data are attenuated.}
\label{fig:gather}
\end{figure}

Figure~\ref{fig:gather} compares the final model with the field records at the same three nodes in
the trace domain. It shows the inline gathers through each node out to 12~km offset at 2 to 16~Hz,
in blocks of 40 traces taken alternately from the observed data and from the synthetic data computed
through the final model with that node as the source.  Beyond 12~km offset, the direct wave arrives
after the end of the 8~s record, so these traces are not shown. At all three nodes, both the direct
water wave and the refracted arrivals ahead of it at long offsets continue across the boundaries
between the observed and synthetic blocks.

\section{Discussion}
\label{sec:discussion}
\label{sec:coupling}%
In this section, we discuss how the three strategies used interact with each other. Although they contribute to
different factors in equation~(\ref{eq:cost}), they are not independent, and two of their couplings
are particularly important.

First, exchanging sources and receivers is a precondition for the encoding.
Equation~(\ref{eq:probe}) gives the length of the probe window required by a frequency set, and the frequency set must be as large as the set of sources fired simultaneously. If the shot positions of the survey were
encoded directly, the probe window over the widest band would be about 7600~s (about 2.1 hours) for
a single iteration, compared with 44~s when the 615 frequency components are assigned to the nodes. Therefore, it is the reduction
of $N_{\mathrm{src}}$ by reciprocity that makes the frequency set affordable in the first place. In other
words, the savings of the two strategies multiply, but reciprocity has to be applied before the
encoding.

Second, the frequency set affects the memory as much as the run time. The peak device memory consists of one
term proportional to the stored shell in equation~(\ref{eq:shell}) and another term proportional to
the share of the domain resident on each device,
\begin{equation}
\label{eq:mem}
\mathrm{peak}(R) \;=\; a\,A_{\mathrm{shell}}(R)\,n_{\mathrm{tail}} \;+\; \frac{b}{R},
\end{equation}
where the second term includes the wavefields, the CPML memory variables
\citep{KomatitschMartin2007}, the rendered model and its gradient. Measurements of two decomposition
topologies on the same 2 to 16~Hz problem give $a = 2.49$~bytes per shell cell per stored time step
and $b = 94.9$~GB. Because it is fitted to the 2 to 16~Hz band, this model is valid for the fine
bands, where memory is the limit. Combining equations~(\ref{eq:tail}) and~(\ref{eq:mem}), we
find that the peak device memory increases linearly with $N$ through $n_{\mathrm{tail}}$. To
minimize the run time, the frequency set should contain as many frequency components as possible, since more components spread
the fixed overhead $O$ over more sources. However, the peak memory predicted by
equation~(\ref{eq:mem}) for such a frequency set then exceeds the device memory, as happened at 2 to 14 and 2
to 16~Hz on 80~GB GPUs. Therefore, the second and third strategies have to be designed together,
since $N$ and $R$ appear in the same inequality, $a\,A_{\mathrm{shell}}(R)\,n_{\mathrm{tail}}(N) +
b/R \le M_{\mathrm{device}}$.
\section{Conclusions}
We extended IFWI to three-dimensional field OBN data by combining it with
frequency-selection source encoding, source--receiver reciprocity and domain decomposition. On the
SEG/EAGE Overthrust model, the proposed workflow recovers the thrust belt, the shallow channel, and
the low-velocity layer from a linear starting model, and reduces the model error from 454 to
215~m~s$^{-1}$ in 47 minutes on four A100 GPUs. On the Gorgon field data, starting from a model that
was inverted from random network weights with a well prior, a seven-band 2 to 16~Hz cascade took
5.30 hours on four H200 GPUs. The synthetic data computed through the final model match the observed
direct and refracted arrivals, and the inverted model agrees with a withheld well except between 2.0
and 3.25~km, where it is faster than the log, possibly because of anisotropy.
\appendix

\section{Construction of the starting model}
\label{app:start}
The starting model of the multiscale inversion was also built by implicit inversion, so no
traveltime tomogram or other background velocity model is used in the workflow. The construction is
shown in Figure~\ref{fig:startbuild}. The network is a SIREN with a width of 256, an input layer and
six hidden layers, and its output is the velocity itself. With random initial weights, it produces an
almost uniform velocity of $3.66\pm0.05$~km~s$^{-1}$ below the seabed, while the water velocity remains at 1.5~km~s$^{-1}$ (Figure~\ref{fig:startbuild}a). Starting from this random model, the network
was first inverted with the 2 to 4~Hz band of the whole survey, using a set of 48 frequency components, down to 4~km
depth for 1000 iterations, which took 4.5 hours on one 80~GB NVIDIA A100 GPU. The inverted model is
shown in Figure~\ref{fig:startbuild}b.

Figure~\ref{fig:startbuild}c compares the velocity profile of this model at the North Gorgon~1 well
with the log of that well, which is not used in any step of the construction, and with the random
start (gray dashed line). The inverted profile follows the log down to about 2~km, with a
root-mean-square (RMS) difference of 66~m~s$^{-1}$ (2.5\%) between 0.55 and 1.5~km. Below about
2~km, however, the model collapses toward the water velocity, with a median of 1.65~km~s$^{-1}$ at
3~km. In this depth range, the model lies in the null space of the data, since models that differ
there by more than 1~km~s$^{-1}$ fit the data equally well. The reason is the low-velocity interval
rather than the frequency band. Along the North Gorgon~1 log, the velocity reaches 3.36~km~s$^{-1}$
at 1.74~km, decreases to 2.23~km~s$^{-1}$ at 2.17~km, and is as fast again only below 3.37~km. Rays
traced through the log show that no diving wave turns between 1.74 and 3.42~km, and that the diving
waves turning deeper emerge at the surface only beyond about 8~km offset and 4~s. The reflections
from the top and base of the interval constrain the velocity contrasts there, but hardly the
velocity within the interval. This follows from the ray geometry and holds in any frequency band. At
2 to 4~Hz, the interval is even less visible, because at long wavelengths diffraction partly fills
the gap that the shadow zone leaves in the refracted arrivals. Therefore, what the network renders
in this null space is its own extrapolation rather than an inversion result. In the first 100
iterations, the whole model becomes slower, from the random 3.66~km~s$^{-1}$ to about 2~km~s$^{-1}$.
Above 2~km, the diving waves then bring the model back toward the log, whereas below 2~km nothing in
the data counteracts this trend, so the model keeps becoming slower until the end of the run.

To address this issue, the inversion was repeated with a well prior that constrains the model
between 2 and 4~km (Figures~\ref{fig:startbuild}d--f). Well logs have also been used as training labels
to constrain neural-network-based elastic FWI \citep{WuGeng2026}. The prior is a penalty on the rendered
velocity $v$,
\begin{equation}
\label{eq:prior}
J_{\mathrm{w}} \;=\;
\frac{1}{2}\,\mathrm{mean}\Bigl[W(x,y)\,m(z)\,\bigl(v-v_{\mathrm{w}}\bigr)^{2}\Bigr],
\end{equation}
where $v_{\mathrm{w}}$ is a blend of the logs of the North Gorgon~2 and~4 wells smoothed over 200~m
vertically, $W(x,y)$ is the lateral weight, and $m(z)$ is the depth weight. The lateral weight is
built from a Gaussian function with a standard deviation of 4~km around each well, so it decreases
to 0.5 at 4.7~km from the wells and to 0.1 at 8.6~km (Figure~\ref{fig:startbuild}d). The depth
weight is 0 above 2~km, where the data already constrain the model and the logs differ from each
other by up to 1.9~km~s$^{-1}$ (Figure~\ref{fig:startbuild}f); it increases with a cosine taper
between 2.0 and 2.5~km and equals 1 below (Figure~\ref{fig:startbuild}e). The gradient of the prior
in equation~(\ref{eq:prior}) is added to the data gradient after being rescaled to 10\% of the norm
of the data gradient. The North Gorgon~1 well was withheld for validation. With the prior
(Figure~\ref{fig:startbuild}g), the inversion preserves the shallow part and follows the logs below
2~km (Figure~\ref{fig:startbuild}i). Between 0.5 and 4~km, its RMS difference from the withheld log
is 87~m~s$^{-1}$, compared with 1180~m~s$^{-1}$ without the prior. Note that the agreement above
2~km comes from the data alone, because the prior weight is 0 there, and the constraining logs could
not have provided it: North Gorgon~2 differs from North Gorgon~1 by 890~m~s$^{-1}$ (RMS) between 1.2
and 2~km, and the North Gorgon~4 log starts at 1.95~km.

Then, the 4~km model was extended to 8~km (Figures~\ref{fig:startbuild}h and i) by blending it, with
a cosine taper between 4.0 and 4.4~km, into a common linear trend. This trend increases from
4.25~km~s$^{-1}$ at 4.2~km (the mean of the two constraining logs at this depth) to 4.60~km~s$^{-1}$
at 8.14~km. The inversion window was then extracted from the result on the 75~m grid of the first
band. Finally, the uppermost 150~m below the seabed was replaced by a linear ramp from
1550~m~s$^{-1}$ to the model's own value 150~m below the seabed (Figure~\ref{fig:startbuild}i), and
the resulting starting model is shown in Figure~\ref{fig:start}. This step corrects for the coarse
grid of the starting-model inversion, on which the seabed and the nodes lying on it are placed only
to the nearest 75~m cell, and the modeled arrivals are therefore late. The inversion compensates for
this with a thin fast layer right below the water, in the first two cells and with velocities of up
to 2.7~km~s$^{-1}$, which fits the data on the coarse grid but not on a finer one. At the center
node of Figure~\ref{fig:startqc}, the 2 to 4~Hz arrivals at 2 to 9~km offset computed through this
model are within a median of 20~ms of the data on the 75~m grid, but 125~ms early on the 18.75~m
grid. At the three nodes of that figure, they are 80 to 160~ms early on the fine grid, and the ramp
alone brings them to within 30~ms. The well prior reduces the lateral detail, so the starting model
is close to one-dimensional below 2~km. This is acceptable for a starting model whose task is to
provide the long wavelengths, while the layering is left to the inversion.

\section{Details of the encoding and the network}
\label{app:encoding}
In conventional source encoding, each source is assigned a weight $c_{s}$, and the weighted sum of
the sources is fired \citep{Krebs2009, BenHadjAli2011}. One simulation then produces
\begin{equation}
\label{eq:encsum}
u \;=\; \sum_{s=1}^{N} c_{s}\,u_{s},
\end{equation}
where $u_{s}$ is the wavefield that source $s$ would produce alone. The encoded wavefield in
equation~(\ref{eq:encsum}) is compared with the observed data encoded by the same weights. For
weights of unit modulus, such as random polarities or random phases, the misfit becomes
\begin{equation}
\label{eq:crosstalk}
\begin{split}
J_{\mathrm{enc}} &= \frac{1}{2}\Bigl\|\sum_{s} c_{s}\bigl(\mathcal{R}u_{s}-d_{s}\bigr)\Bigr\|^{2}\\
&= \frac{1}{2}\sum_{s}\bigl\|\mathcal{R}u_{s}-d_{s}\bigr\|^{2}
   \;+\; \underbrace{\frac{1}{2}\sum_{s}\sum_{j\neq s}\overline{c_{j}}\,c_{s}\,
   \bigl\langle \mathcal{R}u_{s}-d_{s},\,\mathcal{R}u_{j}-d_{j}\bigr\rangle}_{\text{crosstalk}},
\end{split}
\end{equation}
where $\overline{c_{j}}$ is the complex conjugate of $c_{j}$, and
$\langle\mathbf{a},\mathbf{b}\rangle=\sum_{m}a_{m}\overline{b_{m}}$ is the inner product of all
data samples. The first term is the conventional misfit in equation~(\ref{eq:fwi}), while the second
term, the crosstalk, couples the residuals of different sources and introduces the same cross terms
into the gradient. Since random weights satisfy $\mathbb{E}[\overline{c_{j}}c_{s}] = 0$ for $j\neq
s$, the crosstalk vanishes in expectation but not in any single realization. Therefore, the encoding
is redrawn at each iteration so that the crosstalk averages out over many iterations. The residual
crosstalk adds variance to every gradient and limits the number of sources that can be summed to
what the optimizer can tolerate.

Note that the following comparison does not mean that this construction should be dismissed. A
conventionally encoded simulation runs for an ordinary record length, which makes it the least
expensive encoding per iteration. Thus, it remains the appropriate choice when the acquisition suits
it and the crosstalk averages out acceptably. It classically requires the fixed-receiver assumption,
under which every source is recorded by every receiver. When this assumption does not hold, the
encoding can still be applied, but the missing traces introduce crosstalk that does not average out
and reduces the accuracy of the inversion. The assignment of different frequencies to the sources, rather than
random weights, eliminates this requirement \citep{Dai2013, HuangSchuster2018}. This construction,
which is described next, achieves an exact separation at the cost of a longer record.

The frequency assignment must satisfy one admissibility condition, $0 < k_{s} < n_{p}/2$,
which excludes the zero-frequency term and all frequencies at or above the Nyquist frequency.
It also prevents two frequency bins from mirroring each other about the Nyquist frequency, since
$k_{i}+k_{j} < n_{p}$ for every pair of sources. Since this condition applies to individual frequency
components, any subset of an admissible frequency set is also admissible. Therefore, the observed coefficients
can be extracted once for the largest frequency set that will be used, and any smaller batch drawn from this
table remains exactly separable. In other words, the table is extracted only once and each batch
uses a subset of its frequency components.

After decoding, each source is compared not through a trace, but through one complex number per
receiver, which is the coefficient at the frequency component that the source fired. Because the assignment of
frequency components to sources is redrawn at every iteration, the table extracted from the field data contains one
coefficient per frequency component for every source--receiver pair, giving $N$ coefficients per pair in each
band. For a single band, this is fewer numbers than a trace whenever $N$ is smaller than the number
of time samples. However, over a multi-band cascade, the tables together can be as large as the
records themselves, so the main gain is not in storage. Instead, each iteration reads one number per
pair from a table that is built only once, rather than re-reading and filtering the records. This
table is built in a single pass over the field data before the inversion starts, for the full
frequency set that will be used, and the admissibility condition above allows every later batch to be drawn
from it.

For the multiscale inversion, equation~(\ref{eq:inr}) is used as an update to the starting model,
where $\mu(\mathbf{x})$ is the starting model itself and $\sigma=500$~m~s$^{-1}$, so the network
represents only the update added by the inversion. The network $f_{\theta}$ consists of an
anisotropic hash encoding \citep{WangAniso2026}, followed by a bias-free sinusoidal network with a
width of 256, an input layer and two hidden layers, and the coordinates $\mathbf{x}$ are normalized
to $[0,1]^{3}$. The hash encoding has 16 levels with two features per level and a table of $2^{22}$
entries, and the first 12 levels are used from the first iteration. Along the depth, inline and
crossline directions, the resolution of the hash grid increases from 13, 10 and 5 at the coarsest
level to 166, 126 and 63 at the finest used level, which corresponds to cell sizes from about 630 to
49~m vertically and from about 2.1~km to 170~m laterally. The network has 5.60 million parameters in
total, while the model grid of the finest band has 276.9 million cells, which is about 50 times the
number of network parameters. The network weights are optimized by the Adam optimizer with a learning rate of
$10^{-4}$. The water column, defined by the picked seabed, is fixed to 1500~m~s$^{-1}$ when the
model is rendered, so that the inversion does not update the known water velocity.

\section{Observed data and check of the starting model}
\label{app:qc}
\setcounter{figure}{0}
Figure~\ref{fig:rings} shows constant-time slices of the observed data at 2, 3, 4 and 5~s,
band-passed to 2 to 16~Hz. Figures~\ref{fig:rings}a--d are built from the common receiver gather of
the center node, where each of the $230{,}826$ recorded traces, out to 13.1~km offset, is plotted at
its shot position and sampled at the given time. Under reciprocity, each of these slices is a
snapshot of the wavefield that the node would radiate as a source. Figures~\ref{fig:rings}e--h are
built in the same way from the common shot gather of the shot fired closest to the node, 27~m away
from it, with one trace for each of the 651 nodes that recorded this shot, plotted at the node
positions. As a result, the receiver gather is sampled by the dense shot carpet, whereas the shot
gather is sampled only by the node array. This is why the slices in the lower row are coarser and
end at the edge of the node patch.

\begin{figure}[htbp]
\centering
\includegraphics[width=\textwidth]{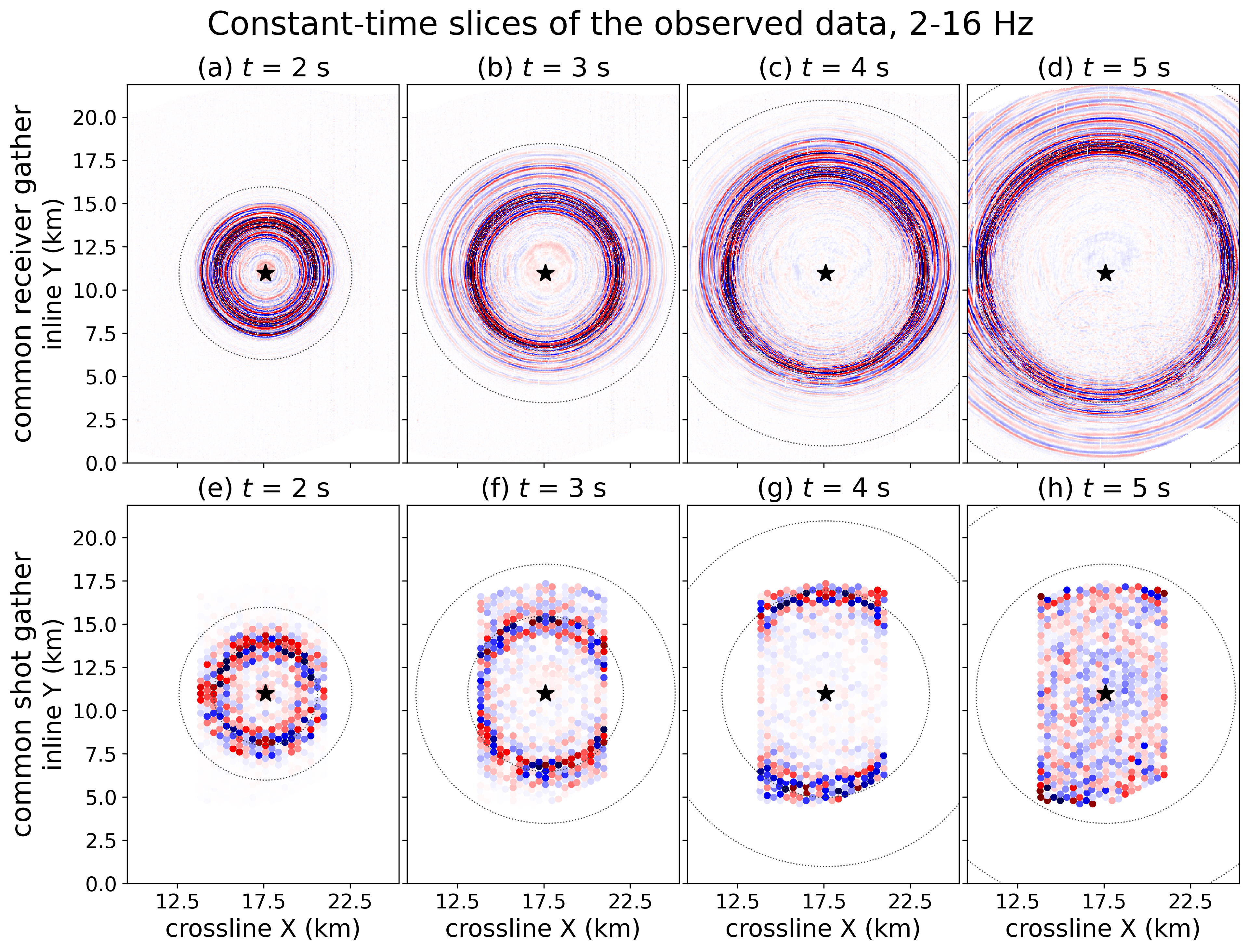}
\caption{Constant-time slices of the observed data at the 2 to 16~Hz range, plotted at true relative amplitude.
(a)--(d) The common receiver gather of the center node, with one trace per shot plotted at the shot
positions. (e)--(h) The common shot gather of the shot fired 27~m from that node, with one trace per
node plotted at the node positions. The dotted circles mark the distances traveled at 1.5 and
2.5~km~s$^{-1}$.}
\label{fig:rings}
\end{figure}

\begin{figure}[htbp]
\centering
\includegraphics[width=0.85\textwidth]{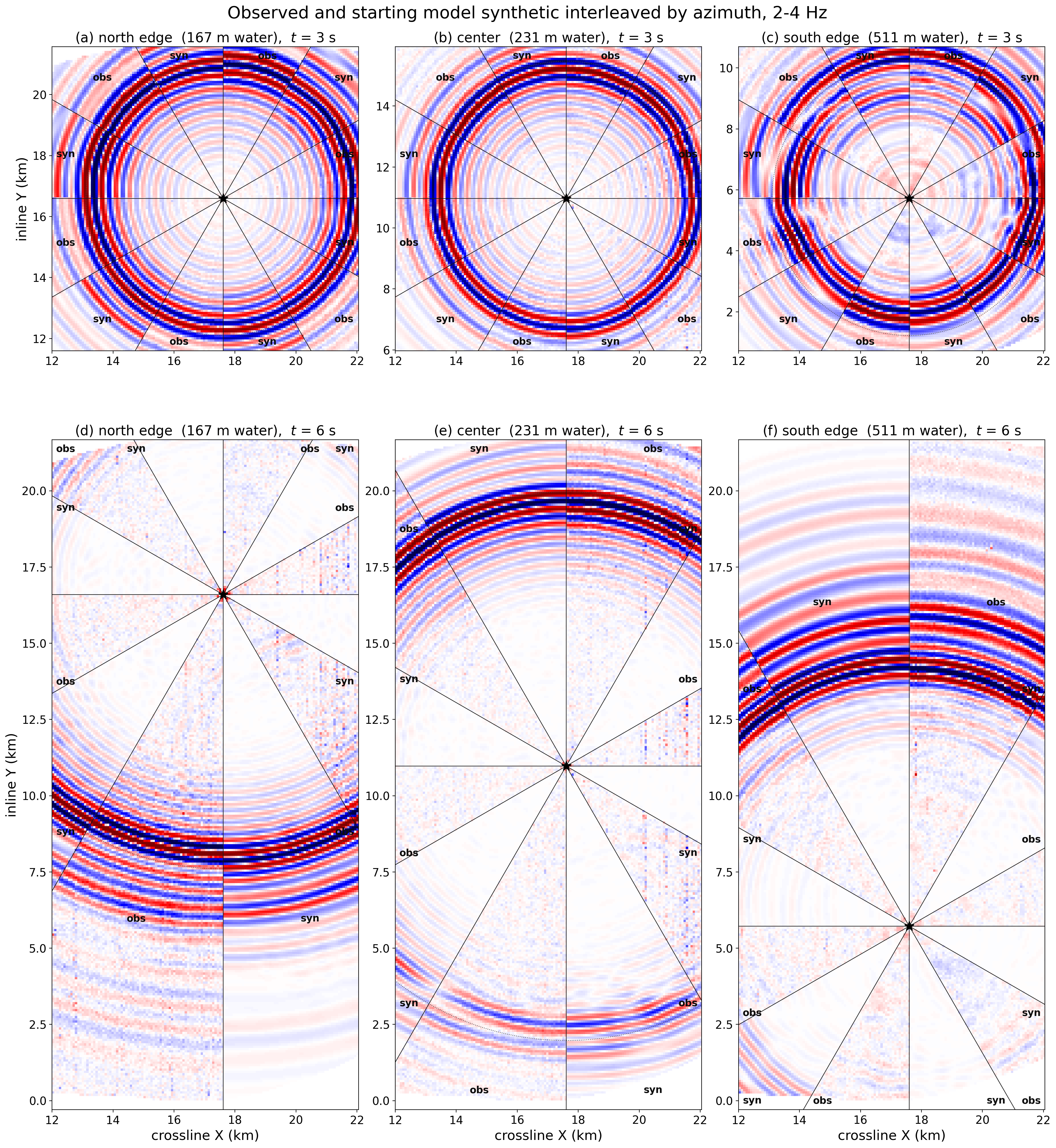}
\caption{Comparison between the starting model and the field data. The observed and synthetic
constant-time slices at the 2 to 4~Hz range, with the synthetic data computed through the starting model, are
interleaved in $30^{\circ}$ azimuthal wedges around the north-edge (a, d), center (b, e) and
south-edge (c, f) nodes. (a)--(c) $t=3$~s, showing the window in the crossline direction and 5~km on
either side of the node in the inline direction. (d)--(f) $t=6$~s, showing the whole window.}
\label{fig:startqc}
\end{figure}

To verify the starting model against the field data, we compare the observed and synthetic data at
the three nodes marked in Figure~\ref{fig:cov} (Figure~\ref{fig:startqc}). These nodes are located
at the north edge, the center and the south edge of one crossline through the array, with water
depths of 167, 231 and 511~m, respectively.  The observed and synthetic constant-time slices at 2 to
4~Hz are then interleaved in $30^{\circ}$ azimuthal wedges around the node, at 3~s near the node
(Figures~\ref{fig:startqc}a--c) and at 6~s over the whole window (Figures~\ref{fig:startqc}d--f). At
6~s, the direct wave has traveled 9~km, and the far offsets ahead contain refracted arrivals.
At both times and at all three nodes, the wavefronts of the direct wave, and at 6~s also the
refracted arrivals beyond it, continue across the boundaries between the observed and synthetic
wedges without a visible step. When measured trace by trace at 2 to 9~km offset, the synthetic
arrivals through the starting model are within a median of 14, 20 and 28~ms of the observed ones at
the north edge, the center, and the south edge, respectively. Through the final model, these values
are 8, 20 and 18~ms.

\section*{Code availability}
{\raggedright
Name of the code: 3DIFWI-PUB. Developer: Shaowen Wang.
Contact: shaowen.wang@kaust.edu.sa. Year first available: 2026. Hardware requirements: a Linux
computer with one NVIDIA GPU with 48~GB of memory, or several GPUs with the model divided among them. Program language: Python. Software required: Python 3.9 or later,
PyTorch, NumPy, SciPy, Matplotlib, h5py and the open-source wave-equation solver sweep-solver 0.3.6
(\url{https://github.com/DeepWave-KAUST/sweep}). Program size: about 850 lines of Python. License:
MIT. The scripts reproduce the SEG/EAGE Overthrust example and are available at
\url{https://github.com/DeepWave-KAUST/3DIFWI-PUB}. The Gorgon field data are proprietary, so the field example
cannot be reproduced from public data.\par}
\section*{Data availability}
The Gorgon ocean-bottom-node data are proprietary and cannot be shared. The SEG/EAGE Overthrust model
\citep{Aminzadeh1995} is publicly available and is archived at Zenodo
(\url{https://doi.org/10.5281/zenodo.4252588}).

\section*{CRediT authorship contribution statement}
\textbf{Shaowen Wang:} Conceptualization, Methodology, Software, Validation, Investigation,
Visualization, Writing -- original draft. \textbf{Tariq Alkhalifah:} Conceptualization, Supervision,
Funding acquisition, Writing -- review \& editing.

\section*{Declaration of competing interest}
The authors declare that they have no known competing financial interests or personal relationships
that could have appeared to influence the work reported in this paper.

\section*{Funding}
This work was supported by King Abdullah University of Science and Technology (KAUST) and the
sponsors of the DeepWave consortium.
\section*{Acknowledgments}
The authors thank the DeepWave sponsors for their support. We also thank KAUST for its continued support. Special thanks are extended to Anusha Saker from Chevron and Gary Hampson from DUG for their help in
accessing the Gorgon ocean-bottom-node dataset.

\bibliographystyle{elsarticle-harv}
\bibliography{refs}

\end{document}